\documentclass[lettersize,journal]{IEEEtran}
\usepackage{xcolor}  
\usepackage[colorlinks,linkcolor=blue,anchorcolor=blue,citecolor=blue, urlcolor=black]{hyperref} 
\usepackage{amsthm} 
\usepackage{algorithmic}
\usepackage{array} 
\usepackage[caption,font=footnotesize]{subfig}
\usepackage[english]{babel}  
\usepackage[T1]{fontenc}  
\usepackage[utf8]{inputenc}  

\usepackage{url} 
\usepackage{threeparttable}
\usepackage{amsmath,amsfonts,amssymb,bm}
\usepackage[ruled,vlined]{algorithm2e}
\usepackage{multirow}
\usepackage{stmaryrd}
\usepackage{enumitem}
\usepackage{chngcntr} 
\usepackage{framed}  
\usepackage{tikz}

\newtheorem{theorem}{Theorem}
\newtheorem{lemma}{Lemma}

\usepackage{graphicx} 
\usepackage{booktabs} 
\usepackage[normalem]{ulem}
\usepackage{cite}
\usepackage{stfloats}
\usepackage{makecell}
\usetikzlibrary{positioning, arrows.meta, shapes.geometric, backgrounds, fit, calc}

\newcommand*\emptycirc[1][1ex]{\tikz \draw (0,0) circle (3.5pt);}  
\newcommand*\fullcirc[1][1ex]{\tikz \fill (0,0) circle (3.5pt);}
\newcommand*\halfcirc[1][3.5pt]{%
  \tikz[baseline=-0.6ex]{
    \draw (0,0) circle (#1);
    \fill (0,#1) arc[start angle=90,end angle=270,radius=#1] -- cycle;
  }}
  
\usepackage{bbding}
\newcommand*{\circled}[1]{\lower.7ex\hbox{\tikz\draw (0pt, 0pt)%
    circle (.5em) node {\makebox[0.5em][c]{\small #1}};}}
    
\newcommand{\CrossDID}{\ensuremath{\text{CrossDID}}}
\newcommand{\PPBTS}{\ensuremath{\text{PPBTS}}}

\newcommand{\CAM}{\ensuremath{\text{CAM}}}
\newcommand{\CICS}{\ensuremath{\text{CICS}}}
\newcommand{\CGE}{\ensuremath{\text{CGE}}}

\newcommand{\NIZK}{\ensuremath{\text{NIZK}}}

\newcommand{\C}[1]{\mathcal{C}_{#1}}

\newcommand{\U}[1]{\mathcal{U}_{#1}}
\newcommand{\I}[1]{\mathcal{I}_{#1}}
\newcommand{\V}[1]{\mathcal{V}_{#1}}

\newcommand{\CSize}{{n}}

\newcommand{\Setup}{\ensuremath{\mathsf{Setup}}}
\newcommand{\DKG}{\ensuremath{\mathsf{DKG}}}
\newcommand{\UEval}{\ensuremath{\mathsf{UEval}}}
\newcommand{\CEval}{\ensuremath{\mathsf{CEval}}}
\newcommand{\Refresh}{\ensuremath{\mathsf{Refresh}}}
\newcommand{\UAgg}{\ensuremath{\mathsf{UAgg}}}

\newcommand{\Verify}{\ensuremath{\mathsf{Verify}}}

\newcommand{\CrossSetup}{\ensuremath{\mathsf{CrossSetup}}}
\newcommand{\CrossReg}{\ensuremath{\mathsf{CrossReg}}}
\newcommand{\CrossIssue}{\ensuremath{\mathsf{CrossIssue}}}
\newcommand{\CrossVerify}{\ensuremath{\mathsf{CrossVerify}}}
\newcommand{\CrossRevUpdate}{\ensuremath{\mathsf{CrossRevUpdate}}}
\newcommand{\CrossVerNonRev}{\ensuremath{\mathsf{CrossVerNonRev}}}

\newcommand{\Audit}{\ensuremath{\mathsf{Audit}}}
\newcommand{\CrossAudit}{\ensuremath{\mathsf{CrossAudit}}}

\newcommand{\VerifyEndorse}{\ensuremath{\mathsf{VerifyEndorse}}}
\newcommand{\Endorse}{\ensuremath{\mathsf{Endorse}}}

\newcommand{\CInit}{\ensuremath{\mathsf{CInit}}}
\newcommand{\CEvolve}{\ensuremath{\mathsf{CEvolve}}}

\newcommand{\Commit}{\ensuremath{\mathsf{Commit}}}
\newcommand{\Prove}{\ensuremath{\mathsf{Prove}}}

\newcommand{\VerifyMT}{\ensuremath{\mathsf{VerifyMT}}}
\newcommand{\VerifySMT}{\ensuremath{\mathsf{VerifySMT}}}

\newcommand{\node}{\ensuremath{\text{node}}}

\usepackage[capitalise]{cleveref}

\begin{document}

\title{CrossDID: Privacy-preserving and Accountable Cross-chain\texorpdfstring{\\}{ }Decentralized Identity Management\texorpdfstring{\\}{ }with Proactive Committees}

\author{
Jie~Yin,~\IEEEmembership{}
       Fuyi~Wang,~\IEEEmembership{}
        Yang~Xiao,~\IEEEmembership{}
        Qingqi~Pei,~\IEEEmembership{}
        Lichuan~Ma,~~\IEEEmembership{}
        Bowen~Zhao,~~\IEEEmembership{}
        Jianfeng~Ma,~~\IEEEmembership{}
       and~Jianying~Zhou~\IEEEmembership{}%
\vspace{-0.1cm}
\IEEEcompsocitemizethanks{

\IEEEcompsocthanksitem Jie Yin, Yang Xiao,  Qingqi Pei, Lichuan Ma, Bowen Zhao,
and Jianfeng Ma  are with Xidian University, Xi’an, China. (\protect E-mail: yinjie@xidian.edu.cn, yxiao@xidian.edu.cn, qqpei@mail.xidian.edu.cn, lcma@xidian.edu.cn, zhaobowen@xidian.edu.cn, jfma@mail.xidian.edu.cn).
\vspace{-0.05cm}
\IEEEcompsocthanksitem Fuyi Wang is with the Enterprise AI and Data Analytics Hub, RMIT University, VIC 3053, Australia. (\protect E-mail: fuyi.wang@rmit.edu.au).
 \vspace{-0.05cm}
\IEEEcompsocthanksitem Jianying Zhou is with the Singapore University of Technology and Design, Singapore 487372. (\protect E-mail: jianying\_zhou@sutd.edu.sg).
\IEEEcompsocthanksitem  
{\it (Corresponding authors: Yang Xiao and Qingqi Pei.)}  
}
}

\maketitle

\begin{abstract}

Decentralized identity (DID) deployments remain fragmented across heterogeneous blockchains, so a verifier in one domain cannot readily validate identity and credential states maintained in another. Existing cross-chain protocols mainly support asset transfer or generic state relaying, and long-lived committees remain vulnerable to mobile adversaries that accumulate signing shares across epochs. We propose $\CrossDID$, a privacy-preserving and accountable framework for cross-chain DID and verifiable credential (VC) state certification under proactive committee evolution. At its core, proactive predicate blind threshold signatures ($\PPBTS$) allow a committee to jointly endorse a typed identity-state object only when its hidden witness satisfies an object-specific predicate. $\PPBTS$ protects witness privacy, provides publicly verifiable evidence for malformed authenticated responses, and refreshes shares across epochs under a stable verification key. Built on $\PPBTS$, $\CrossDID$ certifies DID registrations, issuer-authorized credential-state roots, and revocation states for independent target-domain verification while rejecting stale revocation states. We formally prove the security of $\PPBTS$ and establish authenticity, privacy, accountable auditing, proactive security, and rollback resistance for $\CrossDID$. Under a standardized verifier-side workload, $\CrossDID$ demonstrates at least a 12.6$\times$ improvement in verification efficiency over three state-of-the-art cross-chain DID schemes, at a combined target-chain verification cost of 167,375 gas.
\end{abstract}


\section{Introduction} \label{sec:introduction}
\IEEEPARstart{D}{ecentralized} identity (DID) has emerged as an important paradigm for user-centric identity management, enabling users to control cryptographically verifiable identifiers and credentials without relying on centralized providers~{\cite{maram2021candid,mazzocca2025survey,wang2024cryptgraph}}. Representative DID systems and initiatives across industry and the public sector, including
ION~\cite{microsoft_ion}, Sovrin~\cite{windley2021sovrin}, {and} EBSI~\cite{ebsi_eu}, demonstrate the broad applicability of decentralized identifiers and VCs in establishing globally verifiable, user-centric trust infrastructures at scale.
While decentralized identifiers inherently facilitate trust across organizational boundaries, most physical deployments remain confined to isolated underlying ledgers. Consequently, a verifier on one ledger cannot directly authenticate DID registrations, credential-state roots, or revocation states maintained on an incompatible ledger.

Cross-chain protocols provide a natural basis for interoperability, but existing solutions fall into two categories with distinct limitations. First, generic protocols, such as atomic swaps~\cite{thyagarajan2022universal,zhang2022pxcrypto,xu2023scope,jiang2024balancing}, as well as notary and committee-based bridges~\cite{axelar_whitepaper,yin2022bool}, primarily facilitate application-agnostic asset and message transfers. Due to their application-agnostic nature, these protocols cannot verify whether a relayed identity state is source-authorized and context-bound, nor can they ensure that a revocation update is rollback-resistant against the target ledger's latest accepted state.
Second, DID-oriented schemes~\cite{xie2021crosschain,xie2023cross,bai2023crosschain,zecchini2023building,zhang2025efficient,tran2024crosscert,davecc2025,relaydid2025,vc-revocation-bridge-2025} address interoperability through fragmented, operation-specific mechanisms for authentication, binding, credential verification, and revocation synchronization. As summarized in Table \ref{tab001}, both approaches ultimately lack a unified certification interface capable of holistically verifying DID registrations, issuer-authorized credential-state roots, and revocation states at the target boundary.

More critically, in adversarial cross-chain environments, neither approach provides the advanced cryptographic properties required for robust trust delegation. Specifically, they fail to simultaneously guarantee: (1) selective witness privacy during certification~{\cite{fan2026server}}; (2) authenticated partial-response accountability to publicly trace malformed committee responses~{\cite{long2024fedcl}}; and (3) proactive security. Because DID attestation is a long-lived process, static committees remain highly vulnerable to mobile adversaries capable of gradually accumulating signing shares across epochs. While proactive resharing can invalidate compromised shares, seamlessly evolving the committee without disrupting the stable verification key on the target chain remains an unresolved hurdle. Taken together, these limitations raise a central question:
\textit{How can source-domain identity states be uniformly certified for rollback-resistant target acceptance, while preserving witness privacy, enabling public accountability, and preventing cross-epoch share accumulation?}

Realizing this certification requires a committee to endorse a blinded request only when its hidden evidence satisfies the corresponding predicate. This reveals a fundamental cryptographic tension: naively combining threshold blind signatures~{\cite{crites2023snowblind,reichle2025threshold,lehmann2025stronger,wang2024threshold}}, predicate-oriented schemes~\cite{maji2011attribute,qiu2023predicate}, and proactive refresh mechanisms~\cite{gennaro1999dkg,benhamouda2020can,boneh2024proactive} fails to achieve accountable, predicate-constrained endorsement. Although algebraic checks reject malformed partial responses, existing systems~\cite{crites2023snowblind,sonnino2019coconut} fail to trace their origin, allowing malicious requesters to frame honest members. Conversely, requiring members to authenticate hidden messages inherently breaks blindness. Furthermore, evolving the committee against mobile adversaries~\cite{boneh2024proactive} requires epoch-specific authentication keys, while target chains demand a stable verification key. As summarized in Table~\ref{tab002}, this unresolved gap motivates our privacy-preserving and accountable endorsement mechanism under committee evolution.

To address these gaps, we propose $\CrossDID$, a privacy-preserving and accountable framework for cross-chain identity-state certification under proactive committee evolution. $\CrossDID$ shifts interoperability from merely relaying data to uniformly certifying context-bound, typed identity states for target-chain acceptance. At its cryptographic core, we design proactive predicate blind threshold signatures ($\PPBTS$). $\PPBTS$ allows a committee to jointly endorse an identity object only when its hidden witness satisfies an object-specific predicate, successfully combining predicate-constrained blindness, publicly verifiable partial responses, and epoch-wise share refresh under a stable verification key. Within this architecture, privacy is deliberately scoped: public object contexts (e.g., chains, epochs, policies, and finality evidence) remain explicitly visible, while blinded representatives, private witnesses, and undisclosed attributes are strongly protected during endorsement. $\CrossDID$ thereby provides a unified DID and VC certification interface with clear boundaries for privacy, accountability, and proactive security. Our main contributions are summarized as follows:

\begin{table*}[!t]
\vspace{-0.1cm}
\centering
\caption{Functional comparison of representative asset-centric and DID-oriented cross-chain solutions.}
\label{tab001}
\setlength{\tabcolsep}{4pt}
\renewcommand{\arraystretch}{1.05}
\begin{tabular}{@{}lcccccc@{}}
\toprule
Scheme family & Type & State Verif. & Selective Privacy & Resp. Account. & Rev. Rollback & Proactive Sec. \\
\midrule
Atomic-swap and payment-channel protocols~\cite{thyagarajan2022universal,han2024p2c2t}
& CC-AM & \emptycirc & \emptycirc & \emptycirc & \emptycirc & \emptycirc \\

Privacy-preserving sidechain bridges~\cite{garoffolo2020zendoo,li2022zerocross}
& CC-AM & \emptycirc & \emptycirc & \emptycirc & \emptycirc & \emptycirc \\

Committee or notary-based bridges~\cite{zhang2022pxcrypto,xu2023scope,jiang2024balancing}
& CC-AM & \emptycirc & \emptycirc & \halfcirc & \emptycirc & \emptycirc \\

DID anchoring and cross-chain authentication~\cite{xie2021crosschain,xie2023cross,bai2023crosschain}
& CC-DID & \halfcirc & \emptycirc & \halfcirc & \emptycirc & \emptycirc \\

Cross-domain VC verification~\cite{zhang2025efficient,zecchini2023building,tran2024crosscert}
& CC-DID & \halfcirc & \halfcirc & \emptycirc & \emptycirc & \emptycirc \\

DID lifecycle or revocation bridges~\cite{davecc2025,relaydid2025,vc-revocation-bridge-2025}
& CC-DID & \halfcirc & \halfcirc & \halfcirc & \halfcirc & \emptycirc \\
\midrule
$\CrossDID$
& CC-DID & \fullcirc & \fullcirc & \fullcirc & \fullcirc & \fullcirc \\
\bottomrule
\end{tabular}

\footnotesize
\vspace{1mm}
CC-AM = cross-chain asset management; CC-DID = cross-chain DID authentication or interoperability.
State Verif. = verifiable target-domain acceptance of DID/VC states;
Selective Privacy = protection of private witnesses, including openings and undisclosed attributes;
Resp. Account. = public diagnosis of authenticated malformed responses
without framing; 
Rev. Rollback = rejection of sequences no newer than the latest target-accepted sequence for the same source context;
Proactive Sec. = security against mobile corruption across committee epochs.
\fullcirc = supported; \emptycirc = not supported; \halfcirc = partially supported.
\vspace{-0.2cm}
\end{table*}

\begin{table*}[!t]
\vspace{-0.1cm}
\caption{Comparison of cryptographic certification primitives. \fullcirc = supported; \emptycirc = not supported.}
\label{tab002}
\centering
\small
\setlength{\tabcolsep}{4pt}
\begin{tabular}{lcccccc}
\toprule
Properties 
& \makecell{Multi/Aggregate\\Signature~\cite{boneh2018compact,boneh2003aggregate}}
& \makecell{Threshold Blind\\Signature~\cite{crites2023snowblind,reichle2025threshold,lehmann2025stronger}}
& \makecell{Attribute-Based\\Signature~\cite{maji2011attribute}}
& \makecell{Predicate-Aggregate\\Signature~\cite{qiu2023predicate}}
& \makecell{Proactive\\Threshold~\cite{gennaro1999dkg,benhamouda2020can,boneh2024proactive}}
& \makecell{$\PPBTS$} \\
\midrule
Succinct verification     & \fullcirc  & \fullcirc  & \emptycirc & \fullcirc  & \fullcirc  & \fullcirc \\
Threshold authorization   & \emptycirc & \fullcirc  & \emptycirc & \emptycirc & \fullcirc  & \fullcirc \\
Predicate authorization        & \emptycirc & \emptycirc & \fullcirc  & \fullcirc  & \emptycirc & \fullcirc \\
Blind signing             & \emptycirc & \fullcirc  & \emptycirc & \emptycirc & \emptycirc & \fullcirc \\
Response accountability     & \emptycirc & \emptycirc & \emptycirc & \emptycirc & \emptycirc & \fullcirc \\
Proactive continuity        & \emptycirc & \emptycirc & \emptycirc & \emptycirc & \fullcirc  & \fullcirc \\
\bottomrule
\end{tabular}
\end{table*}

\begin{itemize} [leftmargin=*,topsep=0pt]
\item \textbf{Cross-chain identity-state certification.}
{We propose $\CrossDID$, which uniformly certifies source-domain DID registrations, issuer-authorized credential-state roots, and revocation states for independent target-domain acceptance, without altering local DID and VC workflows.}

\item \textbf{Privacy-preserving and accountable endorsement.}
{We design proactive predicate blind threshold signatures ($\PPBTS$), which allow a committee to endorse an identity object only when its hidden witness satisfies an object-specific predicate. $\PPBTS$ provides publicly verifiable evidence for malformed partial responses and refreshes shares across epochs under a stable verification key.}

\item \textbf{Security guarantees.} We formalize the security model of $\PPBTS$ and prove that $\CrossDID$ achieves authenticity, privacy, accountable auditing, proactive security, and rollback resistance under threshold-bounded mobile corruptions.

\item \textbf{Implementation and evaluation.}
We implement $\CrossDID$ across heterogeneous blockchains. {It demonstrates at least a 12.6$\times$ improvement in verification efficiency over state-of-the-art cross-chain DID schemes, with predicate-proof verification below 20\,ms and a combined target-chain verification cost of 167,375 gas.}
\end{itemize} 

The rest of this paper is organized as follows. Section~\ref{sec:related} reviews related work. Section~\ref{sec:preliminary} presents preliminaries. Section~\ref{sec:problem} defines the system and security models. Section~\ref{method}  presents $\CrossDID$ and its $\PPBTS$ core. Sections~\ref{sec:secure} and~\ref{sec:evaluation} provide the security analysis and performance evaluation. Section~\ref{sec:conclusions} concludes this paper.

\vspace{-0.1cm}

\section{Related Work}\label{sec:related}

\subsection{DID and Cross-chain DID Systems}
{Single-domain DID systems follow the issuer--holder--verifier model and use decentralized identifiers~\cite{DIDFoundation2020} and verifiable credentials~\cite{VCsmodel2019}, with privacy-preserving proofs~\cite{vc-di-bbs}. Public-chain systems such as uPort~\cite{lundkvist2017uport} provide public verifiability, permissioned systems such as SmartDID~\cite{yin2022smartdid} and FutureDID~\cite{deng2024futuredid} improve governance, and CanDID~\cite{maram2021candid} improves deployability. Their identity states, however, are verified within a single ledger or domain.}
{Cross-chain DID schemes use DID or VC evidence for application-specific interactions~\cite{xie2021crosschain}, node identity governance~\cite{xie2023cross}, or contract-based authentication~\cite{bai2023crosschain}. Later work supports identity binding and data transfer~\cite{zecchini2023building}, credential reuse with privacy-preserving verification~\cite{tran2024crosscert,zhang2025efficient}, and lifecycle events, including issuance~\cite{davecc2025}, authentication~\cite{relaydid2025}, and revocation synchronization~\cite{vc-revocation-bridge-2025}.}
{These schemes remain fragmented and do not jointly support context-bound identity-state authentication, selective privacy, committee accountability, proactive security, rollback-resistant revocation updates, and lightweight target-chain verification.}

\subsection{Generic Cross-chain Interoperability Protocols} 
{Generic interoperability protocols include relay or side-chain architectures, HTLC-based atomic swaps, and committee or notary-based bridges~\cite{axelar_whitepaper,thyagarajan2022universal}. Privacy-oriented protocols improve anonymity for asset transfers~{\cite{han2024p2c2t,garoffolo2020zendoo,li2022zerocross,wang2022towards}}, while committee-based bridges improve robustness and threshold authorization~{\cite{yin2022bool,zhang2022pxcrypto,xu2023scope,jiang2024balancing,shu2026trustworthy}}. These protocols target value transfer or message relay, and therefore cannot provide the authorization, freshness, privacy, and committee-evolution guarantees required for DID and VC state acceptance.}

\subsection{Cryptographic Certification Primitives} 
{Existing primitives address the requirements of $\CrossDID$ only in isolation (Table~\ref{tab002}). Multi-signatures and aggregate signatures~\cite{boneh2018compact,boneh2003aggregate} require visible messages. Threshold blind signatures~\cite{crites2023snowblind,reichle2025threshold,lehmann2025stronger} hide messages but neither enforce predicates nor trace malformed partial responses. Attribute-based signatures~\cite{maji2011attribute,qiu2023predicate} and proactive threshold systems~\cite{gennaro1999dkg,benhamouda2020can,boneh2024proactive} offer expressive policies and mobile-adversary resistance, but do not jointly support blind endorsement and public accountability.}
{Coconut~\cite{sonnino2019coconut} supports blind issuance and unlinkable disclosure, targeting presentation-layer privacy rather than cross-chain state certification. Accountable threshold signatures~\cite{boneh2024proactive} identify the signers of an \textit{already aggregated} signature, whereas $\PPBTS$ achieves \textit{pre-aggregation response-level diagnosis}, publicly identifying members who submit invalid partial responses to blinded requests.}

\vspace{-1mm}
\section{Preliminaries} 
\label{sec:preliminary}
Let $\mathbb{G}_1$, $\mathbb{G}_2$, and $\mathbb{G}_T$ be cyclic groups of prime order $p$, with generators $g,h\in\mathbb{G}_1$ and
$g_2\in\mathbb{G}_2$. Let $\hat e:\mathbb{G}_1 \times \mathbb{G}_2 \rightarrow \mathbb{G}_T$ be a non-degenerate bilinear pairing. We use $H_0:\{0,1\}^* \rightarrow \mathbb{G}_1$ and $H_1:\{0,1\}^* \rightarrow \mathbb{Z}_p$ as cryptographic hash functions. We use an EUF-CMA-secure signature scheme
$\mathsf{Sig}=({\mathsf{KGen}},\mathsf{Sign},\mathsf{Verify})$ to
authenticate committee responses.

Time is divided into epochs $e=0,1,2,\ldots$. In epoch $e$, the committee, its size, and threshold are denoted by $\mathcal{C}^{(e)}$, $n_e$, and $t_e$, respectively. When committee parameters remain unchanged across epochs, we simply write $n$ and $t$. We reserve $M$ for the number of eligible candidate nodes considered during committee selection.

\textbf{Commitments and zero knowledge.}
We use Pedersen commitments~\cite{pedersen1991non}. For a message $\mu\in\mathbb{Z}_p$ and a random blinding factor $r\leftarrow\mathbb{Z}_p$, a commitment is computed as
$
c=\Commit(\mu;r)=g^\mu h^r.
$
It is perfectly hiding and computationally binding under the discrete-logarithm assumption, assuming $\log_g h$ is unknown. We also use a NIZK proof system $\Pi^{\NIZK}=(\Setup,\Prove,\Verify)$ in the common-reference-string model. For an NP relation $\mathcal{R}$, a proof $\pi_{\mathsf{zk}}\leftarrow\Prove(crs,x,w)$ convinces a verifier that there exists a witness $w$ such that $(x,w)\in\mathcal{R}$, without revealing $w$. The scheme satisfies standard completeness, knowledge soundness, and zero-knowledge properties. The prototype instantiates this interface with
Groth16~\cite{groth2016size}. 

\textbf{Authenticated state proofs.}
We use Merkle-type authenticated data structures only through their verification interfaces. A Merkle membership proof $\pi_{\mathsf{mt}}$ is accepted if
$
\VerifyMT(rt_{\mathsf{mt}},v_{\mathsf{mt}},\pi_{\mathsf{mt}})=1,
$
showing that leaf value $v_{\mathsf{mt}}$ is included under root $rt_{\mathsf{mt}}$. A sparse Merkle proof $\pi_{\mathsf{smt}}$ is accepted if
$
\VerifySMT(rt_{\mathsf{smt}},k,v_{\mathsf{smt}},\pi_{\mathsf{smt}})=1,
$
showing that key $k$ is bound to value $v_{\mathsf{smt}}$ under root $rt_{\mathsf{smt}}$.

\begin{figure}[!t]
\centering
\includegraphics[width=\linewidth]{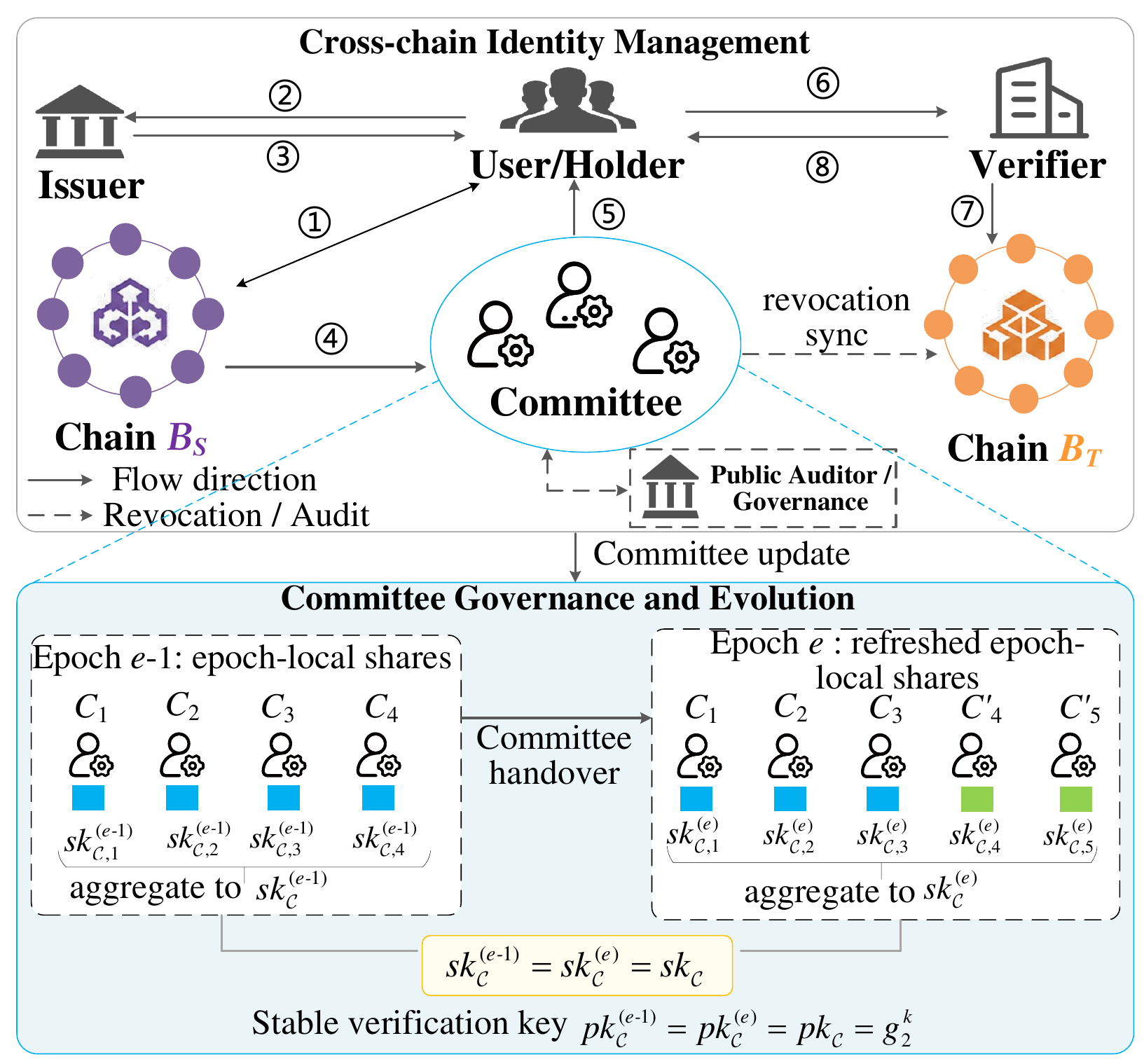}
\caption{System architecture and flow of $\CrossDID$: \protect\circled{1}=DID registration, \protect\circled{2}=credential request, \protect\circled{3}=claim verification and VC issuance, \protect\circled{4}=credential-state endorsement and anchoring, \protect\circled{5}{=}endorsement-proof return, \protect\circled{6}=proof presentation, \protect\circled{7}=target-chain verification of the VC proof, $\PPBTS$ endorsement, and revocation state, and \protect\circled{8}=verification-result return.}
\label{fig_61}
\vspace{-0.35cm}
\end{figure}

\section{System Model, Threat Model and Design Goals}
\label{sec:problem}

\subsection{System Model}
{As illustrated in Fig.~\ref{fig_61}, $\CrossDID$ extends the standard W3C architecture with a decentralized certification bridge and involves the following entities:}

\begin{itemize}[leftmargin=*,topsep=0pt]
\item \textbf{Blockchain domains ($\mathcal B_S$ and $\mathcal B_T$).} {The source chain $\mathcal B_S$ anchors local DID registries and credential states; the target chain $\mathcal B_T$ hosts the verifier's application logic.}
\item \textbf{Issuer ($\I{}$).} {Operating in $\mathcal B_S$, the issuer grants credentials and anchors credential states or revocation registries.}
\item \textbf{Holder ($\U{}$).} {The holder controls a DID, receives credentials, requests cross-chain certification, and uses NIZK proofs to hide sensitive attributes.}
\item \textbf{Verifier ($\V{}$).} {Residing in $\mathcal B_T$, the verifier evaluates the holder's presentation, the committee endorsement, and the revocation state.}
\item \textbf{Cross-chain committee ($\C{}^{(e)}$).} {The active committee in epoch $e$ verifies public evidence against $\mathcal B_S$ and jointly generates threshold signatures over hidden states.}
\end{itemize}

\textbf{Cross-chain workflow.} 
{The holder registers a DID on $\mathcal B_S$ (\protect\circled{1}) and obtains VCs from the issuer (\protect\circled{2}, \protect\circled{3}). The holder then submits a blinded request to the committee, which verifies the public evidence on $\mathcal B_S$ (\protect\circled{4}) and returns a threshold endorsement (\protect\circled{5}) over the typed identity object ($O_{\mathsf{reg}}$, $O_{\mathsf{iss}}$, or $O_{\mathsf{rev}}$). The holder relays this proof to the verifier (\protect\circled{6}), who authenticates it on $\mathcal B_T$ (\protect\circled{7}) and outputs the decision (\protect\circled{8}). Committee membership and epoch-local shares update over time to resist mobile adversaries (e.g., replacing node $C_4$ with $C'_4$ and $C'_5$), while the global signing key, and thus the verification key $pk_{\C{}}$, stays unchanged.}

\subsection{Threat Model}
\label{sec_def}
 We consider a PPT mobile adversary following proactive threshold models~\cite{gennaro1999dkg,benhamouda2020can,boneh2024proactive}. Each epoch defines one corruption window. Let $\mathcal A_e$ contain all committee members corrupted during epoch $e$, where $|\mathcal A_e|<t_e$. The corrupted set may change across epochs. The adversary may corrupt users, verifiers, and issuers, submit invalid state objects or malformed responses, and delay, withhold, or replay cross-chain updates. A corrupted issuer may act under its own key but cannot forge evidence for an honest issuer.

We assume that participating blockchains provide data integrity and the finality evidence required for typed-object validation. Proactive security further assumes secure share delivery~{\cite{wang2024trustmis}} and timely erasure of old shares. Finally, epoch anchoring prevents refresh equivocation.

\subsection{Design Goals}
{$\CrossDID$ aims to provide the following properties.}

\textbf{Identity-state authentication.}
A DID or VC state is accepted only if bound to the correct object type, value, and context, alongside valid source authorization, state evidence, committee endorsement, and membership or revocation proofs.

\textbf{Selective privacy.}
{During certification, the committee accesses only public inputs (context, type-specific public fields, public evidence); representatives and private witnesses remain hidden. Target-chain verifiers learn nothing beyond explicitly disclosed attributes.}

\textbf{Committee accountability.}
{Malformed responses are publicly attributable to their sender without exposing private witnesses, and adversaries cannot frame honest members. Committee silence is not covered.}

\textbf{Proactive security.}
Target-chain verification remains stable as the committee evolves, while shares compromised across different epochs cannot be accumulated to forge a certification.

\textbf{Rollback resistance.}
{The target domain accepts revocation updates only in monotone sequence, which does not guarantee delivery of newer source-domain updates.}

\textbf{Lightweight verification.}
The target chain verifies credential and revocation states using compact root-based proofs and certified revocation sequences, without re-executing source-chain identity logic.

\section {\CrossDID\ Design}
\label{method}

\subsection{Overview and Workflow of \CrossDID}

\begin{figure}[!t]
\centering
\includegraphics[width=1.0\linewidth]{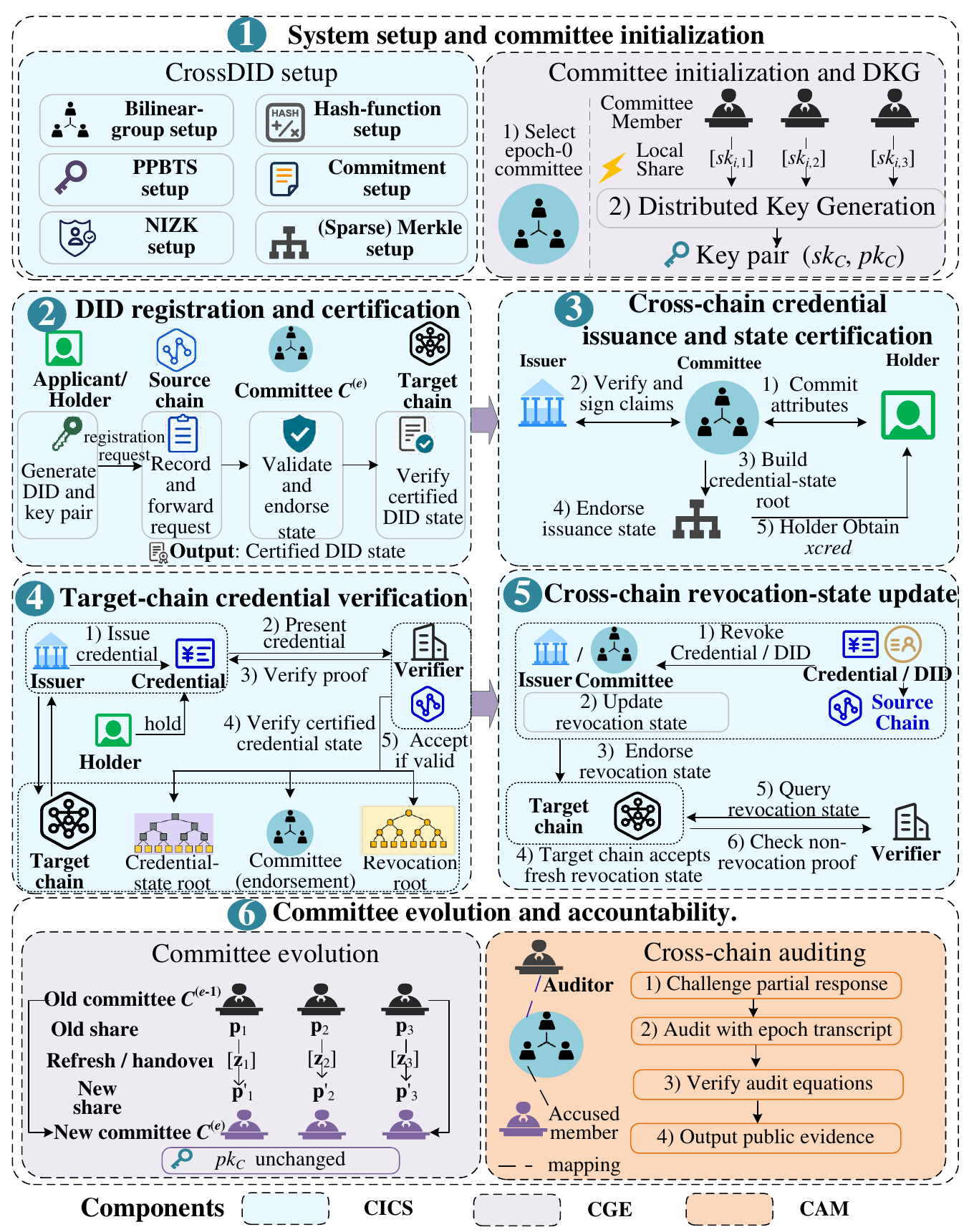}
\caption{Workflow of $\CrossDID$. Steps 1--5 show the main DID/VC state-certification and verification path, while Step 6 shows committee evolution and public auditing as supporting mechanisms.}
\label{fig_21}
\vspace{-0.25cm}
\end{figure}

{As shown in Fig.~\ref{fig_21}, $\CrossDID$ comprises \textit{three components} connected through a typed-object endorsement interface built on $\PPBTS$.}

\begin{enumerate}
    \item \textit{Cross-chain identity-state certification (\CICS).}    {It certifies DID registration, credential, and revocation states for target-chain verification.} 

    \item \textit{Committee governance and evolution (\CGE).}
    {It evolves the committee and its epoch-local keys while preserving the stable verification key $pk_{\C{}}$.}

    \item \textit{Cross-chain accountability mechanism (\CAM).}
     {It produces publicly verifiable evidence of malformed partial responses without exposing private witnesses.}
\end{enumerate}

\subsection{Proactive Predicate Blind Threshold Signatures (\PPBTS) }\label{buildingblock}

\subsubsection{Motivation} {An algebraic check can detect a malformed partial response but cannot prove its origin, allowing a malicious requester to frame an honest member. Signing only the response permits replay across predicates, chains, or epochs, while signing the hidden message compromises blindness.}

To address these issues, $\PPBTS$ introduces
\emph{context-bound blind-response certificates}. A canonical request identifier $\mathsf{rid}$ commits to its blinded signing point, predicate proof, application context, and epoch. Each member authenticates its partial response under $\mathsf{rid}$, while the anchored epoch transcript binds its authentication key to the member and epoch. This enables $\Audit$ to distinguish authenticated malformed
responses from fabricated, replayed, or cross-context evidence without revealing the hidden representative or witness.

\begin{figure}[!t]
\centering
\resizebox{\columnwidth}{!}{
\sffamily
\begin{tikzpicture}[
  font=\large, 
  >=Stealth,
  actor/.style={
    draw=black, thick, fill=white, rounded corners=2pt,
    minimum width=2.4cm, minimum height=0.6cm,
    align=center, font=\large\bfseries
  },
  actionbox/.style={
    draw=black, thick, fill=white, rounded corners=2pt,
    align=left, inner sep=5pt, 
    font=\large 
  }, 
  result/.style={
    rounded corners=2pt, draw=black, thick, minimum height=0.4cm,
    align=center, inner xsep=4pt, font=\normalsize\bfseries, fill=white
  },
  flow/.style={->, thick, draw=black},
  lifeline/.style={draw=black!70, dashed, thick},
  publicline/.style={->, draw=black!50, densely dashed, thick},
  note/.style={font=\normalsize, align=center, fill=white, inner sep=2pt}
]

\def\colU{0}
\def\colC{4.8} 
\def\colA{9.6} 

\node[draw=black, thick, rounded corners=2pt,
      text width=14cm, align=center, inner sep=4pt]
      (anchor) at (4.8, 1.6) {
      \textbf{Anchored epoch state} \Large $\mathsf{cp}^{(e)}=\left(e,pk_{\C{}},H_1(\langle\tau^{(e)}\rangle),rt_{\mathsf{roster}}^{(e)}\right)$ \normalsize \\[2pt]
      \Large $\tau^{(e)}:\ i\mapsto(vk_i^{(e)}, avk_i^{(e)})$ \normalsize
      };

\node[actor] (user)     at (\colU, 0) {Requester $\mathcal{U}$};
\node[actor] (member)   at (\colC, 0) {Committee $\mathcal{C}_i$};
\node[actor] (auditor)  at (\colA, 0) {Public Auditor};

\draw[lifeline] (user.south) -- (\colU, -12.5);
\draw[lifeline] (member.south) -- (\colC, -12.5);
\draw[lifeline] (auditor.south) -- (\colA, -12.7);

\draw[publicline] (anchor.south) ++(-3.0,0) -- ($(user.north)+(0,0.05)$); 
\draw[publicline] (anchor.south) ++(-1.0,0) -- ($(member.north)+(0,0.05)$);
\draw[publicline] (anchor.south) ++(2.4,0) -- ($(auditor.north)+(0,0.05)$);

\node[actionbox, anchor=north, text width=4.3cm] (ueval) at (\colU, -0.6) {
  \textbf{1. UEval}\\[2pt]
  \Large $\mu=H_0(\mathsf{tag}, \eta, \xi)$ \normalsize \\[1.3pt]
  \Large $bm=\mu^r, \pi\gets \mathsf{NIZK}$ \normalsize \\[1.3pt]
  \Large $\mathsf{rid}=H_1(\dots)$ \normalsize\\[1.3pt]
  \Large $x=(\xi,bm)$ \normalsize
};
\draw[flow] (\colU+2.3, -2.2) -- node[note, above] {\Large $x, \pi, \mathsf{rid}$ \normalsize} (\colC, -2.2);

\node[actionbox, anchor=north, text width=5.4cm, xshift=1.5cm] (ceval) at (\colC, -2.8) {
  \textbf{2. CEval}\\[2pt]
  verify \Large $\tau^{(e)}$ and $\pi$ \normalsize \\[1pt]
  \Large $\bar q_i^{(e)}=bm^{k_i^{(e)}}$ \normalsize \\[1pt]
  \Large $\gamma_i^{(e)}=\mathsf{Sign}(ask_i^{(e)}, \langle i,e,\mathsf{rid},\bar q_i^{(e)}\rangle)$ \normalsize
};

\draw[flow] (\colC-1.4, -5.0) -- node[note, above, inner sep=1pt] {
  \Large $\rho_i^{(e)}=(i, e, \mathsf{rid},$ \normalsize \\
  \Large $\bar q_i^{(e)}, \gamma_i^{(e)})$ \normalsize
} (\colU, -5.0);

\draw[flow] (\colC, -7.0) -- node[note, above] {\Large $x,\pi,\rho_i^{(e)},\tau^{(e)}$ \normalsize} (\colA, -7.0);

\node[actionbox, anchor=north, text width=6.35cm, xshift=-1.3cm] (auditbox) at (\colA, -7.2) {
  \textbf{3. Audit}\\[2pt]
  \textbf{a)} verify context \& \Large $\pi$ \normalsize \\[1pt]
  \textbf{b)} verify \Large $\gamma_i$  under \Large $avk_i^{(e)}$ \normalsize \\[1pt]
  \textbf{c)} test \Large $\hat e(\bar q_i^{(e)},g_2)=\hat e(bm,vk_i^{(e)})$ \normalsize
};

\node[result] (valid) at (\colA, -10.4) {\Large $(1,\bot)$  valid};
\node[result, draw=black!80, text=black!80] (reject) at (\colA, -11.25) {\Large $(0,\bot)$  reject};
\node[result, draw=black, dashed] (fault) at (\colA, -12.1) {\Large $(0,\mathsf{ev})$ fault};

\draw[flow] (auditbox.east) -- ++(0.5,0) |- (valid.east);
\draw[flow] (auditbox.east) -- ++(0.5,0) |- (reject.east);
\draw[flow] (auditbox.east) -- ++(0.5,0) |- (fault.east);

\node[actionbox, text width=4.0cm] (uagg) at (\colU, -10.4) {
  \textbf{4. UAgg}\\[2pt]
  $\ge t_e$ valid certs\\[1pt]
  \Large $\tilde\sigma = bm^k$ \normalsize \\[1pt]
  \Large $y=\tilde\sigma^{r^{-1}}=\mu^k$ \normalsize
};

\draw[flow] (valid.west) -- (uagg.east);

\begin{scope}[on background layer]
  \node[draw=black, thick, fill=black!5, rounded corners=3pt,
        fit={(-2.2, -12.6) (12.2, -15.8)}, inner sep=0pt] (life) {};
\end{scope}

\node[font=\Large, anchor=north west] at (-2.0, -12.6) {Committee lifecycle (outside online path)};

\node[actionbox, text width=4.8cm, align=center, xshift=-0.5cm] (dkg) at (1.2, -14.4) {
  \textbf{Setup/DKG at $e=0$}\\[2pt]
  $pk_{\mathcal{C}}$, shares $(k_i^{(0)},vk_i^{(0)})$\\[1.5pt]
  auth keys $(ask_i^{(0)},avk_i^{(0)})$
};

\node[actionbox, text width=5.6cm, align=center, xshift=0.6cm] (refresh) at (8.3, -14.4) {
  \textbf{Refresh:} $e-1\rightarrow e$\\[2pt]
  fixed $Q\subseteq\mathcal{C}^{(e-1)}, |Q|\ge t_{e-1}$\\[1.5pt]
  fresh keys, $pk_{\mathcal{C}}^{(e)}=pk_{\mathcal{C}}^{(e-1)}$
};

\draw[flow] (dkg.east) -- node[note, above, fill=black!5, yshift=1mm] {\normalsize evolving shares} (refresh.west);
\end{tikzpicture}%
}
\caption{Protocol flow of $\PPBTS$.}
\label{fig:ppbts_interaction}
\vspace{-3mm}
\end{figure}
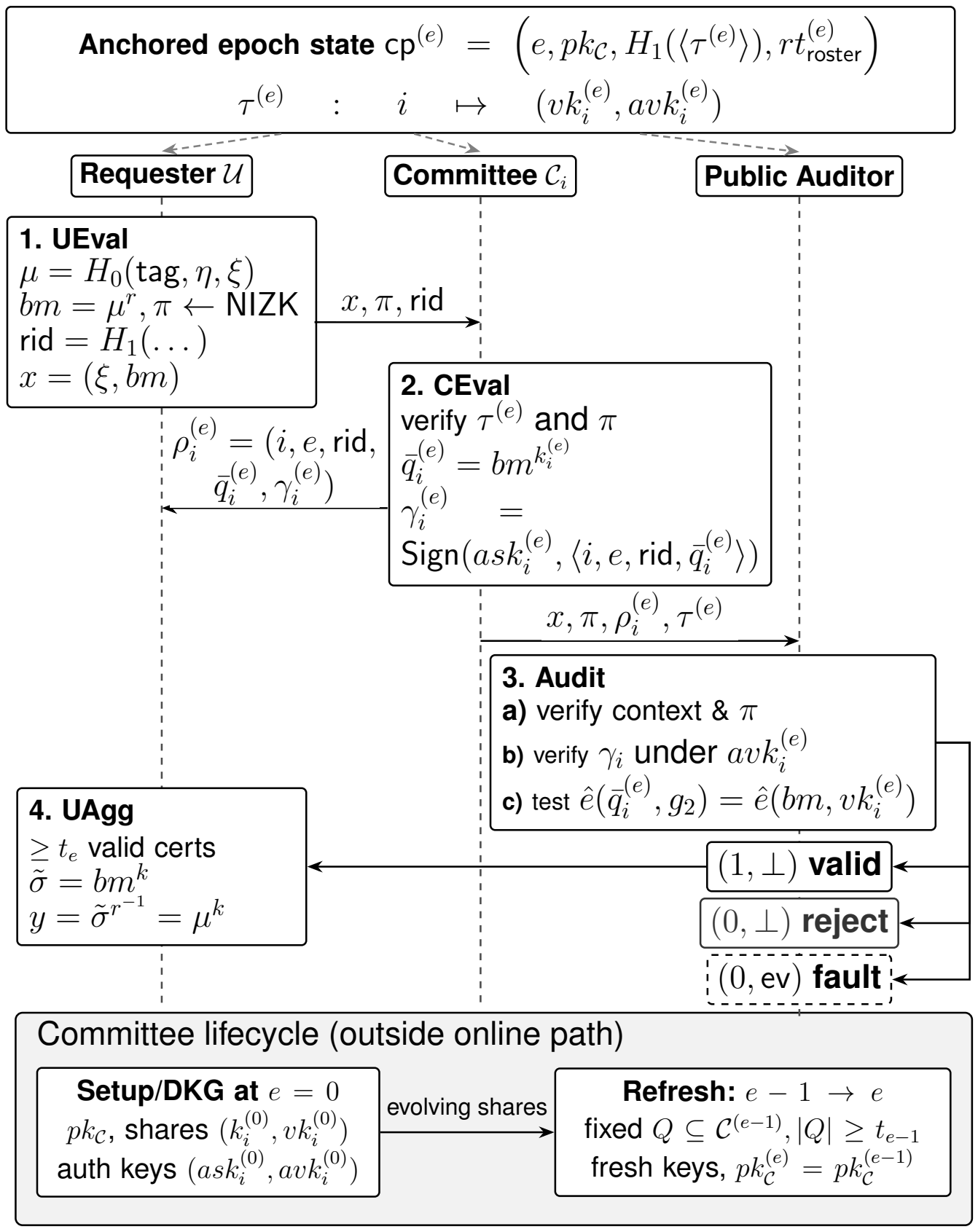

\subsubsection{Definition and Security Properties} 
A $\PPBTS$ scheme is an eight-algorithm tuple
$
\Pi^{\PPBTS}=
(\Setup,\DKG,\UEval,\CEval,\Audit,\UAgg,\Verify,\Refresh).
$
$\Setup$ and $\DKG$ establish the public parameters and committee key material; $\UEval$, $\CEval$, and $\UAgg$ generate a blind predicate-authorized threshold endorsement; $\Verify$ checks the final endorsement; $\Audit$ attributes authenticated malformed partial responses; and $\Refresh$ updates epoch-local shares while preserving the stable verification key $pk_{\C{}}$.

{Let $\Pi=\Pi^{\PPBTS}$. In the following experiments, $\mathcal A$ is PPT and may adaptively corrupt fewer than $t_e$ members in each epoch, and log $\mathcal L$ records completed endorsement sessions. Each success probability or distinguishing advantage must be negligible in $\lambda$.}

\textbf{(a) Predicate unforgeability.}
In $\mathsf{Exp}^{\mathsf{pred\mbox{-}uf}}_{\Pi,\mathcal A}(1^\lambda)$, $\mathcal A$ outputs $(\eta^*,\xi^*,y^*)$. It wins if $\Verify(pk_{\C{}},\eta^*,\xi^*,y^*)=1$, but $\mathcal L$ contains no completed session for $(\eta^*,\xi^*)$ with a witness $\omega^*$ satisfying $\mathcal R_{\mathsf{prd}}
(\xi^*.\mathsf{prd},\xi^*.\mathsf{aux};\eta^*,\omega^*)=1$.

\textbf{(b) Request privacy.}
In $\mathsf{Exp}^{\mathsf{req\mbox{-}priv}}_{\Pi,\mathcal A}(1^\lambda)$, $\mathcal A$ selects two equal-length admissible tuples $(\eta_0,\xi,\omega_0)$ and $(\eta_1,\xi,\omega_1)$ and receives the committee-side transcript generated for a random bit $b$. Before either candidate is linked to a subsequently disclosed object
or final endorsement, $\mathcal A$ outputs $b'$ with advantage $\left|\Pr[b'=b]-1/2\right|$.

\textbf{(c) Context-bound response non-frameability.}
In $\mathsf{Exp}^{\mathsf{resp\mbox{-}nf}}_{\Pi,\mathcal A}(1^\lambda)$, $\mathcal A$ wins if $\Audit$ outputs $\mathsf{ev}\ne\bot$ against an
uncorrupted member $i$ for a partial response that $i$ did not
authenticate for the same request context and epoch. This property also requires a certificate issued for one request context to be rejected under a different request, predicate, target domain, or epoch.

\textbf{(d) Proactive security.}
In $\mathsf{Exp}^{\mathsf{pro}}_{\Pi,\mathcal A}(1^\lambda)$,
$\mathcal A$ observes corrupted epoch-local states across epochs and wins if it reconstructs the signing secret or produces a fresh valid endorsement absent from $\mathcal L$. This property assumes authenticated private resharing, non-equivocating epoch transcripts, completed refreshes, timely erasure, and fewer than $t_e$ corruptions during each epoch.

\subsubsection{Construction}  
{Fig.~\ref{fig:ppbts_interaction} illustrates $\PPBTS$.}

\textbf{Endorsement request.}
For each request, the requester hides a representative $\eta\in\mathbb G_1$ and exposes a public context
$
\xi=(sid,e,\mathsf{ctx},\mathsf{prd},\mathsf{aux}),
$
where $sid$ is a session identifier, $e$ is the committee epoch, $\mathsf{ctx}$ identifies the application and source--target domains, $\mathsf{prd}$ identifies the predicate, and $\mathsf{aux}$ contains its public input.
The context-bound signing point is
$
\mu_{\eta,\xi}:=H_0(\langle\mathsf{tag}_{\mathsf{sig}},\eta,\xi\rangle).
$
For fresh $r\in\mathbb Z_p^*$, the requester computes $bm=\mu_{\eta,\xi}^{r}$ and forms the public request $x=(\xi,bm)$.

\textbf{Canonical request identifier.}
For a proof $\pi_{\mathsf{zk}}$, define
$h_{\pi}:=H_1(\langle\mathsf{tag}_{\pi},
\pi_{\mathsf{zk}}\rangle)$ and $\mathsf{rid}:=
H_1\!\left(
\left\langle
\mathsf{tag}_{\mathsf{req}},
\xi,bm,h_{\pi}
\right\rangle
\right).
$

\textbf{Predicate relation.}
The relation $\mathcal R_{\PPBTS}$ has public input $x=(\xi,bm)$ and witness $wit=(\eta,r,\omega)$. It accepts iff
$
r\in\mathbb{Z}_p^*,\quad
bm=H_0(\langle\mathsf{tag}_{\mathsf{sig}},\eta,\xi\rangle)^r$,
and $\mathcal R_{\mathsf{prd}}(\xi.\mathsf{prd},\xi.\mathsf{aux};\eta,\omega)=1.
$
The object-specific relation $\mathcal R_{\mathsf{prd}}$ binds the representative $\eta$ to the registration, issuance, or revocation evidence defined in Section~\ref{cross_cred}.

\textbf{Epoch authentication.}
For each epoch $e$, the governance registry in the target domain anchors
$\mathsf{cp}^{(e)}=\left(e,pk_{\C{}},H_1(\langle\tau^{(e)}\rangle),rt_{\mathsf{roster}}^{(e)}\right),$ where $rt_{\mathsf{roster}}^{(e)}$ binds each member identity and index to $(vk_i^{(e)},avk_i^{(e)})$. An authenticated transcript $\tau^{(e)}$ is one whose digest and roster root match this checkpoint. For brevity, the algorithms below take $\tau^{(e)}$ as input and implicitly perform this checkpoint validation.

{$\Setup(1^\lambda) \rightarrow pp$:} {The algorithm samples the bilinear groups and generators, and instantiates $H_0$ and $H_1$ with domain-separated labels} $\mathsf{tag}_{\mathsf{sig}}$, $\mathsf{tag}_{\mathsf{obj}}$, $\mathsf{tag}_{\pi}$, 
$\mathsf{tag}_{\mathsf{req}}$, and $\mathsf{tag}_{\mathsf{resp}}$. It generates $crs\leftarrow\NIZK.\Setup(1^\lambda,\mathcal R_{\PPBTS})$ and initializes a signature scheme $\mathsf{Sig}$. The resulting bilinear-group, hash, NIZK, and signature parameters form $pp$.

$\DKG(n_0,t_0,\{\alpha_i^{(0)}\}_{i\in[n_0]})
\rightarrow ( pk_{\C{}}, \tau^{(0)}, $ $\{sk_{\C{i}}^{(0)},vk_{\C{i}}^{(0)},ask_i^{(0)},avk_i^{(0)}\}_{i\in[n_0]})$: 
The initial committee runs a verifiable $t_0$-out-of-$n_0$ $\DKG$ over distinct nonzero evaluation points
$\{\alpha_i^{(0)}\}\subset\mathbb Z_p$. Each qualified dealer $\C{j}$ samples a degree-$(t_0-1)$ polynomial $k_j(X)$, publishes coefficient commitments, and privately distributes its evaluations. Invalid or missing evaluations trigger complaints, and unresolved dealers are disqualified.
After complaint resolution, member $\C{i}$ derives $k_i^{(0)}$ and sets $sk_{\C{i}}^{(0)}=k_i^{(0)}$ and $vk_{\C{i}}^{(0)}=g_2^{k_i^{(0)}}$. It also generates $(ask_i^{(0)},avk_i^{(0)}){\rm\leftarrow}\mathsf{Sig.KGen}(1^\lambda)$ and proves possession of $ask_i^{(0)}$. 
If $k$ is the aggregate constant term, the stable committee key is $pk_{\C{}}:=g_2^k.$ The transcript $\tau^{(0)}$ records the roster, commitments, complaints, and the binding $i\  {\rm\longmapsto} (vk_{\C{i}}^{(0)},avk_i^{(0)}).$ Its digest and roster root are anchored in $\mathsf{cp}^{(0)}$.

{$\UEval(\eta,pk_{\C{}},\xi,\omega) \rightarrow (st_{\U{}},x,\pi_{\mathsf{zk}},\mathsf{rid})$.}
The requester computes $\mu_{\eta,\xi}:=H_0(\langle\mathsf{tag}_{\mathsf{sig}},\eta,\xi\rangle)$, samples $r\leftarrow\mathbb Z_p^*$, and sets $bm:=\mu_{\eta,\xi}^{r}$ and $x:=(\xi,bm)$. It generates $
\pi_{\mathsf{zk}}\leftarrow\NIZK.\Prove(crs,x,wit)$ with $wit=(\eta,r,\omega).$ It derives $\mathsf{rid}$ from $(x,\pi_{\mathsf{zk}})$.
It records the local state $st_{\U{}}:=(pk_{\C{}},\eta,x,\pi_{\mathsf{zk}},r,\mathsf{rid})$ and sends $(\mathsf{rid},x,\pi_{\mathsf{zk}})$ to the committee members.

$\CEval(x,\pi_{\mathsf{zk}},i,sk_{\C{i}}^{(e)},
ask_i^{(e)},\tau^{(e)}) \rightarrow \{\rho_i^{(e)},\bot\}$: 
Member $i$ parses $x{\rm=}(\xi,bm)$ and $\xi=(sid, e,\mathsf{ctx},\mathsf{prd},\mathsf{aux})$. It authenticates $\tau^{(e)}$, checks that $(i,vk_i^{(e)},avk_i^{(e)})$ belongs to the epoch-$e$ roster, and verifies $\NIZK.\Verify(crs,x,\pi_{\mathsf{zk}})=1$. If any check fails, it outputs $\bot$.

Otherwise, it recomputes $\mathsf{rid}$ and calculates $\bar q_i^{(e)}:=bm^{k_i^{(e)}}$. It authenticates this response as $\gamma_i^{(e)}
\leftarrow\mathsf{Sig.Sign}\!\left(ask_i^{(e)},\left\langle
\mathsf{tag}_{\mathsf{resp}},i,e,\mathsf{rid},\bar q_i^{(e)}
\right\rangle\right)$ and returns
$\rho_i^{(e)}:=(i,e,\mathsf{rid},\bar q_i^{(e)},\gamma_i^{(e)}).$ 

$\UAgg(st_{\U{}},\mathbf I,
\{\rho_i^{(e)}\}_{i\in\mathbf I})
\rightarrow y\ \text{or}\ \bot$:
The requester runs $\Audit$ on every received certificate and lets $\mathbf S\subseteq\mathbf I$ contain exactly the indices producing $(1,\bot)$. Any nonempty fault evidence may be forwarded to $\CAM$ but
does not enter aggregation. If $|\mathbf S|<t_e$, the algorithm outputs $\bot$. Otherwise, it computes the Lagrange coefficients $\{\lambda_i^{\mathbf S}(0)\}_{i\in\mathbf S}$ and obtains
\begin{equation}
\widetilde{\sigma}:=
\prod_{i\in\mathbf S}
\left(\bar q_i^{(e)}\right)^{\lambda_i^{\mathbf S}(0)}=
bm^{\sum_{i\in\mathbf S}
\lambda_i^{\mathbf S}(0)k_i^{(e)}}=
bm^k
=
\mu_{\eta,\xi}^{rk}.
\label{sigma_agg}
\end{equation}
It unblinds the aggregate as
$
y
:=
\widetilde{\sigma}^{\,r^{-1}}
=
\mu_{\eta,\xi}^{k}
$
and outputs $y$.
{$\PPBTS$ provides no cryptographic evidence of silence or network unavailability.}

{$\Verify(pk_{\C{}},\eta, \xi,y)\rightarrow b$:} The verifier recomputes
$
\mu_{\eta,\xi}:=H_0(\langle\mathsf{tag}_{\mathsf{sig}},\eta,\xi\rangle)
$
and outputs $1$ iff
$
\hat e(y,g_2)=\hat e(\mu_{\eta,\xi},pk_{\C{}}).
$

$\Audit(i,x,\pi_{\mathsf{zk}},\rho_i^{(e)},\tau^{(e)})
\rightarrow(b,\mathsf{ev})$: The output has three possible interpretations: $ (1,\bot)$  means valid, $
(0,\bot)$ means rejected without attribution,
 $(0,\mathsf{ev})$ means an attributable malformed response.
The auditor parses $x=(\xi,bm)$ and $\rho_i^{(e)}=(i,e,\mathsf{rid},\bar q_i^{(e)},\gamma_i^{(e)}).$ It authenticates $\tau^{(e)}$, resolves $(vk_i^{(e)},avk_i^{(e)})$ from the anchored roster, and recomputes $\mathsf{rid}$ from $(x,\pi_{\mathsf{zk}})$. It also verifies $\NIZK.\Verify(crs,x,\pi_{\mathsf{zk}})=1.$
If the transcript, epoch, roster, request identifier, context, or NIZK proof is invalid, it outputs $(0,\bot)$. 
The auditor then checks
$
\mathsf{Sig.Verify}\left(
avk_i^{(e)},
\langle
\mathsf{tag}_{\mathsf{resp}},
i,e,\mathsf{rid},\bar q_i^{(e)}
\rangle,
\gamma_i^{(e)}
\right)=1.
$
If this check fails, it outputs $(0,\bot)$ because the response cannot
be attributed to member $i$.
For an authenticated response, it checks
$
\hat e(\bar q_i^{(e)},g_2)
=
\hat e(bm,vk_i^{(e)}).
$
If the equation holds, it outputs $(1,\bot)$. Otherwise, it outputs
$
(0,\mathsf{ev}),
$
where
$
\mathsf{ev}
:=
(i,x,\pi_{\mathsf{zk}},\rho_i^{(e)},\tau^{(e)}).
$
{Honest responses satisfy this equation by bilinearity. Therefore, a valid authentication tag together with a failed pairing check proves that member $i$ authenticated a response inconsistent with the blinded request.}

$\textsf{Refresh}\bigl(\mathcal{C}^{(e-1)},\mathcal{C}^{(e)},\{\alpha_l^{(e)}\}_{l\in[n_e]},t_e,\tau^{(e-1)}\bigr)
{\rm\rightarrow} \bigl(\tau^{(e)},$ $\{sk_{\C{l}}^{(e)}, vk_{\C{l}}^{(e)}, ask_l^{(e)},avk_l^{(e)}\}_{l\in[n_e]} \bigr)\ \text{or}\ \bot$:
Let $\mathbf Q\subseteq\mathcal C^{(e-1)}$ be a qualified dealer set
fixed before resharing, with $ |\mathbf Q|\ge t_{e-1}.$ Let
$\{\lambda_j^{\mathbf Q}(0)\}_{j\in\mathbf Q}$ be its Lagrange
coefficients at zero. 
\textit{(1) Dealer resharing.}
Each dealer $\C{j}\in\mathbf Q$ samples a fresh degree-$(t_e-1)$ polynomial $\phi_j^k(x)$ satisfying
$\phi_j^k(0)=\lambda_j^{\mathbf Q}(0)k_j^{(e-1)}$. It publishes coefficient commitments and privately sends $\phi_j^k(\alpha_l^{(e)})$ to each new member $\C{l}\in\C{}^{(e)}$. 
To bind resharing to the old shares, its constant-term commitment must satisfy
$K_{j,0}^{(e)}=\left(vk_j^{(e-1)}\right)^{\lambda_j^{\mathbf Q}(0)}.$
\textit{(2) Receiver verification.}
Each receiver verifies the received evaluations against the
commitments and resolves complaints. The round succeeds only if a fixed set $\mathbf Q$ of at least $t_{e-1}$ old members provides valid contributions. If $\mathbf Q$ changes, its Lagrange coefficients are recomputed and the round restarts. If no such set exists, the procedure aborts and epoch $e-1$ remains active.
\textit{(3) Share derivation.}
Each new member $\C{l}^{(e)}$ computes $k_l^{(e)}:=\sum_{j\in \mathbf Q}\phi_j^k(\alpha_l^{(e)})$ and sets $sk_{\C{l}}^{(e)}=k_l^{(e)}$ and $vk_{\C{l}}^{(e)}=g_2^{k_l^{(e)}}$. It also generates a fresh response-authentication pair $(ask_l^{(e)},avk_l^{(e)})$ and proves possession of $ask_l^{(e)}$. The refreshed transcript $\tau^{(e)}$ binds the new roster to $(vk_l^{(e)},avk_l^{(e)})$ and records the accepted commitments and complaints. Since
$\sum_{j\in\mathbf Q}\phi_j^k(0)
=\sum_{j\in\mathbf Q}\lambda_j^{\mathbf Q}(0)k_j^{(e-1)}=k,
$ the aggregate refresh polynomial has degree at most $t_e-1$ and constant term $k$.
Therefore, 
$
pk_{\C{}}^{(e)}=pk_{\C{}}^{(e-1)}=pk_{\C{}}.
$ 

Epoch $e$ becomes active only after $H_1(\langle\tau^{(e)}\rangle)$ and $rt_{\mathsf{roster}}^{(e)}$ are anchored in $\mathsf{cp}^{(e)}$.  Members then erase their obsolete epoch-$(e-1)$ signing and response-authentication secrets. If the full authenticated transcript is unavailable, new epoch-specific audits and refreshes fail closed, while finalized endorsements remain verifiable under the stable key $pk_{\C{}}$.

\subsubsection{Typed-Object Endorsement Interface}
\label{typed_object}
$\PPBTS$ endorses a hidden group representative, whereas $\CrossDID$ operates on structured DID and VC state objects. To bridge the two levels, each typed object $O_{{\theta}}$ with 
${\theta}\in\{\mathsf{reg},\mathsf{iss},\mathsf{rev}\}$ is mapped to an object representative
$
\eta_{{\theta}}:=H_0(\langle\mathsf{tag}_{\mathsf{obj}},{\theta},O_{{\theta}}\rangle).
$
The representative $\eta_{{\theta}}$ is endorsed by $\PPBTS$, while the object type ${\theta}$ and only the type-specific public fields described below are included in the auxiliary field of
$
\xi_{{\theta}}=(sid,e,\mathsf{ctx},\mathsf{prd},\mathsf{aux})
$
to bind the endorsement to its context. The witness $\omega_{{\theta}}$ proves that $\eta_{{\theta}}$ encodes a well-formed $O_{{\theta}}$ satisfying the predicate. No digest of the complete hidden object is exposed in $\xi_{{\theta}}$, because such a digest would link the blinded request to a later publication of $O_{{\theta}}$.

\textbf{Object endorsement.}
$\Endorse(O_{{\theta}},\xi_{{\theta}},\omega_{{\theta}})\rightarrow\Sigma_{{\theta}}$.
The requester computes
$
(st_{\U{}},x,\pi_{\mathsf{zk}},\mathsf{rid})
\leftarrow
\PPBTS.\UEval(\eta_{{\theta}},pk_{\C{}},\xi_{{\theta}},\omega_{{\theta}}).
$
Each selected committee member $\C{i}$ returns
$
\rho_i^{(e)}
\leftarrow
\PPBTS.\CEval(x,\pi_{\mathsf{zk}},i,
sk_{\C{i}}^{(e)},ask_i^{(e)},\tau^{(e)}).
$
After collecting a set $\mathbf I$ of response certificates, the
requester computes
$
y_{{\theta}}\leftarrow
\PPBTS.\UAgg
\bigl(st_{\U{}},\mathbf I,
\{\rho_i^{(e)}\}_{i\in\mathbf I}\bigr).
$
If $y_{{\theta}}\ne\bot$, it outputs
$
\Sigma_{{\theta}}=(O_{{\theta}},\xi_{{\theta}},y_{{\theta}}).
$

\textbf{Endorsement verification.}
$\VerifyEndorse(pk_{\C{}},\Sigma_{{\theta}})\rightarrow b$ verifies a typed-object endorsement. 
The verifier parses $\Sigma_{{\theta}}=(O_{{\theta}},\xi_{{\theta}},y_{{\theta}})$, checks that the object type and chain context in $\xi_{{\theta}}$ match $O_{{\theta}}$, and recomputes
$
\eta_{{\theta}}:=H_0(\langle\mathsf{tag}_{\mathsf{obj}},{\theta},O_{{\theta}}\rangle)
$
and outputs
$
b\leftarrow \PPBTS.\Verify(pk_{\C{}},\eta_{{\theta}},\xi_{{\theta}},y_{{\theta}}).
$

{The interface is a syntactic wrapper around $\PPBTS$ and introduces no additional assumptions. During endorsement, the committee sees only $\xi_{{\theta}}$, the blinded point, and the required public source evidence; the final endorsement certifies $O_{{\theta}}$, which is visible to the target-chain verifier.}

\subsection{Cross-chain Identity-State Certification (\CICS)}\label{cross_cred}
{Target-chain verifiers validate $\PPBTS$-backed endorsements on typed objects instead of trusting source-chain identity logic.}

\subsubsection{System Setup}
$\CrossSetup(1^\lambda)\rightarrow (pp_{\mathsf{xdid}},st_{\mathsf{rev}}^{(0)})$ initializes the public parameters and the initial revocation state. It runs $\PPBTS.\Setup(1^\lambda)$ and generates parameters for attribute commitments, Merkle proofs, sparse Merkle proofs, and selective-disclosure proofs. The initial revocation state is
$
st_{\mathsf{rev}}^{(0)}=(rt_{\mathsf{rev}}^{(0)},seq_{\mathsf{rev}}^{(0)}),
$
where $rt_{\mathsf{rev}}^{(0)}$ is the empty revocation root and $seq_{\mathsf{rev}}^{(0)}=0$. 

 \subsubsection{DID Registration Certification} 
$\CrossReg(pp_{\mathsf{xdid}},\mathcal B_S,\mathcal B_T,pk_{\C{}})\rightarrow doc_{\U{}}$ certifies a finalized source-chain registration for a designated target chain. User $\U{}$ generates $(sk_{\U{}},pk_{\U{}})$, derives $DID_{\U{}}$, prepares metadata $meta_{\U{}}$, and authorizes the registration by signing the canonical tuple $(\mathsf{reg},DID_{\U{}},pk_{\U{}},h_{\U{}},\nu,\mathcal B_S,\mathcal B_T)$. After the registration transaction is committed, the requester obtains
$
E_{\mathsf{reg}}=(\sigma_{\U{}},\pi_{\mathsf{reg}},\pi_{\mathsf{final}},\mathcal B_S,\mathcal B_T,\nu),
$
where $\pi_{\mathsf{reg}}$ proves inclusion of the authorized registration in a source-chain checkpoint and $\pi_{\mathsf{final}}$ proves that the checkpoint satisfies the stated finality policy. $\CrossDID$ constructs
$
O_{\mathsf{reg}}=(DID_{\U{}},pk_{\U{}},h_{\U{}},\nu,\mathcal B_S,\mathcal B_T,d_{\mathsf{reg}}),
$
where $h_{\U{}}=H_1(\langle meta_{\U{}}\rangle)$, $d_{\mathsf{reg}}=H_1(\langle E_{\mathsf{reg}}\rangle)$, and $\nu$ is the version recorded by that finalized checkpoint. 
The context $\xi_{\mathsf{reg}}$ binds the object type, committee epoch, source and target chain identifiers, finality policy, and the type-specific public fields of $O_{\mathsf{reg}}$. The witness $\omega_{\mathsf{reg}}$ proves controller authorization, registration inclusion, checkpoint finality, version equality, and consistency among $E_{\mathsf{reg}}$, $d_{\mathsf{reg}}$, and
$O_{\mathsf{reg}}$. The requester computes {$\Sigma_{\mathsf{reg}}\leftarrow\Endorse(O_{\mathsf{reg}},\xi_{\mathsf{reg}},\omega_{\mathsf{reg}})$.}
The published DID document is
$
doc_{\U{}}=
(DID_{\U{}},pk_{\U{}},meta_{\U{}},\nu,
E_{\mathsf{reg}},\Sigma_{\mathsf{reg}}).
$
A target-chain verifier reconstructs $O_{\mathsf{reg}}$ from the published document and evidence and accepts only if the object, source and target identifiers, version, finality policy, and $\VerifyEndorse(pk_{\C{}},\Sigma_{\mathsf{reg}})$ all match. This certifies the version finalized at the checkpoint; it does not imply knowledge of a later source-domain update that has not been delivered.

\subsubsection{Credential-State Certification}

$\CrossIssue(att_{\U{}},\mathcal B_S,\mathcal B_T,
pk_{\I{}},pk_{\C{}})
\rightarrow(\textsf{xcred},rt,\pi_{\mathsf{mt}})$
certifies an issuer-authorized credential-state root for cross-domain
use.

The user represents each credential attribute as a committed claim $\textsf{claim}^{*}_j=(a_j,com_j)$, where $a_j$ denotes the attribute name and $com_j$ commits to its value. The issuer signs the resulting
set of committed claims to obtain $\sigma_{\I{}}$. The public issuance evidence is
$
E_{\mathsf{iss}}
=
(\{com_j\}_j,\sigma_{\I{}},
\pi_{\mathsf{src}},\pi_{\mathsf{root}}),
$
where $\pi_{\mathsf{src}}$ provides the source-domain evidence required
by the issuance policy, and $\pi_{\mathsf{root}}$ proves that the
validated commitments are consistently incorporated under root $rt$.
The corresponding evidence digest and typed object are
\begin{equation}
d_{\mathsf{iss}}:=H_1(\langle E_{\mathsf{iss}}\rangle),
\quad
O_{\mathsf{iss}}
=
(rt,\mathcal B_S,\mathcal B_T,pk_{\I{}},d_{\mathsf{iss}}).
\label{eq:cross_issue}
\end{equation}

The context $\xi_{\mathsf{iss}}$ binds the object type, committee epoch,
source and target chain identifiers, issuer, and applicable issuance
policy. The witness $\omega_{\mathsf{iss}}$ proves the validity of the
issuer signature and source evidence, the incorporation of the
committed claims under $rt$, and consistency among
$E_{\mathsf{iss}}$, $d_{\mathsf{iss}}$, and $O_{\mathsf{iss}}$.
The requester computes {$\Sigma_{\mathsf{iss}}\leftarrow\Endorse(O_{\mathsf{iss}},\xi_{\mathsf{iss}},\omega_{\mathsf{iss}})$.}

The resulting cross-chain credential is
$
\textsf{xcred}
=
(cid,pk_{\U{}},\{\textsf{claim}^{*}_j\}_j,
\sigma_{\I{}},rt,\pi_{\mathsf{mt}},\Sigma_{\mathsf{iss}}),
$
where $\Sigma_{\mathsf{iss}}$ certifies the credential-state root and
$\pi_{\mathsf{mt}}$ links the holder's committed claims to that root.

\subsubsection{Target-chain Credential Verification}
$\CrossVerify(pk_{\I{}},pk_{\C{}},\textsf{xcred},
\pi_{\mathsf{sd}},\pi_{\mathsf{nr}},
st_{\mathsf{rev}},\Sigma_{\mathsf{rev}})
\rightarrow\{0,1\}$
verifies a cross-chain credential in the target domain.

The verifier parses $\textsf{xcred}$ and
$\Sigma_{\mathsf{iss}}
=(O_{\mathsf{iss}},\xi_{\mathsf{iss}},y_{\mathsf{iss}})$.
It checks that $O_{\mathsf{iss}}$ and $\xi_{\mathsf{iss}}$ bind the
same credential-state root $rt$, issuer key $pk_{\I{}}$, source chain
$\mathcal B_S$, and intended target chain $\mathcal B_T$.
It accepts the certified root only if {$\VerifyEndorse(pk_{\C{}},\Sigma_{\mathsf{iss}})=1$.}
The verifier then checks $\pi_{\mathsf{mt}}$ against $rt$, verifies
$\sigma_{\I{}}$ under $pk_{\I{}}$, validates the selective-disclosure
proof $\pi_{\mathsf{sd}}$, and {requires $\CrossVerNonRev(cid,\pi_{\mathsf{nr}},st_{\mathsf{rev}},\Sigma_{\mathsf{rev}},pk_{\C{}})=1$.}

\subsubsection{Revocation-state Certification}
{Cross-chain revocation certifies monotonically increasing revocation states for target-chain acceptance.}

a) $\CrossRevUpdate(cid,\mathsf{auth}_{\mathsf{rev}},
st_{\mathsf{rev}},pk_{\C{}})
\rightarrow (st_{\mathsf{rev}}', \Delta,$ $\Sigma_{\mathsf{rev}})$ is the revocation update algorithm. It verifies the authorization and updates the certified revocation state for credential $cid$.
Let $st_{\mathsf{rev}}=(rt_{\mathsf{rev}},seq_{\mathsf{rev}})$ be the current state. Given valid authorization, the revocation authority changes the sparse-Merkle leaf indexed by $cid$ from $0$ to $1$ and generates an update proof $\pi_{\mathsf{upd}}$ for the resulting root
$rt_{\mathsf{rev}}'$. The update is constructed as
\begin{equation}
\begin{aligned}
E_{\mathsf{rev}}
  &= (\mathsf{auth}_{\mathsf{rev}},\pi_{\mathsf{upd}}), \quad
d_{\mathsf{rev}} = H_1(\langle E_{\mathsf{rev}}\rangle),\\
seq_{\mathsf{rev}}'
  &= seq_{\mathsf{rev}}+1,\quad
st_{\mathsf{rev}}'=(rt_{\mathsf{rev}}',seq_{\mathsf{rev}}'),\\
O_{\mathsf{rev}}
  &= (rt_{\mathsf{rev}}',seq_{\mathsf{rev}}',d_{\mathsf{rev}}),\\
\Sigma_{\mathsf{rev}}
  &\leftarrow
  \Endorse(O_{\mathsf{rev}},\xi_{\mathsf{rev}},
  \omega_{\mathsf{rev}}).
\end{aligned}
\label{eq:cross_rev_update}
\end{equation}
Here, $\xi_{\mathsf{rev}}$ binds the object type, committee epoch, source and target domains, revocation authority, and policy. The witness $\omega_{\mathsf{rev}}$ proves the authorization, valid
root transition, sequence increment, and consistency of the endorsed object and its evidence.
The tuple $(st_{\mathsf{rev}}',\Delta,\Sigma_{\mathsf{rev}})$ is
propagated to the target domain, where $\Delta$ supports
non-revocation-witness updates. The target domain accepts it only if $\VerifyEndorse(pk_{\C{}},\Sigma_{\mathsf{rev}})=1$ and
$seq_{\mathsf{rev}}'$ exceeds the latest sequence number accepted for the same source context. 

b) $\CrossVerNonRev(cid,\pi_{\mathsf{nr}},st_{\mathsf{rev}},
\Sigma_{\mathsf{rev}},pk_{\C{}})\rightarrow\{0,1\}$
verifies that credential $cid$ is non-revoked under the latest certified revocation state accepted by the target domain.
Given $st_{\mathsf{rev}}=(rt_{\mathsf{rev}},seq_{\mathsf{rev}})$,
the verifier parses
$\Sigma_{\mathsf{rev}}
=(O_{\mathsf{rev}},\xi_{\mathsf{rev}},y_{\mathsf{rev}})$.
Let $st_{\mathsf{rev}}^{\mathsf{acc}}$ denote the latest revocation state accepted for the same source context. The algorithm outputs $b_{\mathsf{nr}}=1$ exactly when
\begin{equation}
\begin{aligned}
b_{\mathsf{nr}}=1 \iff {}&
O_{\mathsf{rev}}
=(rt_{\mathsf{rev}},seq_{\mathsf{rev}},d_{\mathsf{rev}})
\\[-1pt]
&{}\land
st_{\mathsf{rev}}=st_{\mathsf{rev}}^{\mathsf{acc}}
\\[-1pt]
&{}\land
\VerifyEndorse
(pk_{\C{}},\Sigma_{\mathsf{rev}})=1
\\[-1pt]
&{}\land
\VerifySMT
({rt_{\mathsf{rev}},cid,0},\pi_{\mathsf{nr}})=1 .
\end{aligned}
\label{eq:cross_nonrev}
\end{equation}
Otherwise, it outputs $0$.

\subsection{Committee Governance and Evolution (\CGE)}\label{DCM}
{This component updates committee membership and epoch-local shares while preserving $pk_{\C{}}$, so target-chain verifiers keep the same verification interface.}

\subsubsection{Committee Initialization}
$\CInit(\sigma,\CSize,t_0,
\{\alpha_i^{(0)}\}_{i\in[\CSize]})
\rightarrow
\left(
\C{}^{(0)},
\{sk_{\C{i}}^{(0)},vk_{\C{i}}^{(0)},
ask_i^{(0)},avk_i^{(0)}\}_{i\in[\CSize]},
pk_{\C{}},\tau^{(0)}
\right)$ initializes the epoch-$0$ committee.
Nodes validate the public selection signal, derive public randomness, and rank the eligible participants. The top $\CSize$ nodes form $\C{}^{(0)}$. After the committee is fixed, $\CrossDID$ invokes $\PPBTS.\DKG
(\CSize,t_0,\{\alpha_i^{(0)}\}_{i\in[\CSize]}).$
{The target-domain governance registry then anchors $\mathsf{cp}^{(0)}$, and the full transcript remains in the public committee archive.}

\subsubsection{Committee Evolution} 
$\CEvolve(\mathcal C^{(e-1)},\mathcal C^{(e)},t_e,
\{\alpha_l^{(e)}\}_{l\in[n_e]},\tau^{(e-1)})
\rightarrow
\left\{(
\tau^{(e)},
\{sk_{\C{l}}^{(e)}, vk_{\C{l}}^{(e)},
ask_l^{(e)},avk_l^{(e)}\}_{l\in[n_e]}
)
\ \text{or}\ \bot \right\}$
updates the committee from epoch $e-1$ to epoch $e$.
After the epoch-$e$ committee $\C{}^{(e)}$ is selected,
$\CrossDID$ invokes
$
\PPBTS.\Refresh
\bigl(
\C{}^{(e-1)},\C{}^{(e)},
\{\alpha_l^{(e)}\}_{l\in[n_e]},
t_e,\tau^{(e-1)}
\bigr).
$
{As specified in $\PPBTS.\Refresh$, the procedure aborts and epoch $e-1$ remains active if no qualified set exists. Epoch $e$ becomes active only after $\mathsf{cp}^{(e)}$ is anchored in the target-domain governance registry.}

\subsection{Cross-chain Accountability Mechanism (\CAM)}
\label{trace}

{$\CAM$ publicly audits committee response certificates without revealing the hidden representative or private witness. Object-level semantic validity is enforced separately by the type-specific predicates.}

\subsubsection{Accountable Endorsement Audit}

$\CrossAudit(i,x,\pi_{\mathsf{zk}},
\rho_i^{(e)},\tau^{(e)}) 
\rightarrow(b,\mathsf{ev})$
{runs $\PPBTS.\Audit$ on a committee response certificate.}

{Accepted evidence may trigger member exclusion, a policy-defined penalty, or committee refresh; these are governance actions rather than cryptographic guarantees. $\CAM$ does not attribute silence or network unavailability.}

\section{Security Analysis}
\label{sec:secure}
We first prove $\PPBTS$ correctness and security under the four experiments defined in Section~\ref{buildingblock}. We then show that
typed-object relations and target-domain acceptance extend these guarantees to $\CrossDID$.

\subsection{Correctness of \PPBTS} 
\begin{theorem}[Correctness of $\PPBTS$]
\label{theo:ppbts_correctness}
Let $\Pi^{\PPBTS}
=(\Setup,\DKG,\UEval,\CEval,\Audit,\UAgg,\Verify,\Refresh)$. For any representative $\eta\in\mathbb G_1$, public context $\xi$, and witness $\omega$ satisfying the predicate relation, if at least $t_e$ epoch-$e$ members honestly execute $\CEval$, then $\UAgg$ outputs an endorsement $y$ satisfying {$\Verify(pk_{\C{}},\eta,\xi,y)=1$.}
Moreover, every accepted refresh produces a valid sharing of the same
global secret and preserves $pk_{\C{}}$.
\end{theorem}

\begin{IEEEproof}
\emph{Aggregation correctness.}
{Since any $t_e$ valid epoch-$e$ shares reconstruct $k$, Eq.~\eqref{sigma_agg} gives $\widetilde{\sigma}=\mu_{\eta,\xi}^{rk}$, so $y=\mu_{\eta,\xi}^{k}$. By bilinearity and $pk_{\C{}}=g_2^k$, $\hat e(y,g_2)=\hat e(\mu_{\eta,\xi},pk_{\C{}})$, and thus $\Verify(pk_{\C{}},\eta,\xi,y)=1$.}

\emph{Refresh correctness.}
{For the accepted dealer set $\mathbf Q$, let $\Phi^k(x)=\sum_{j\in\mathbf Q}\phi_j^k(x)$. It has degree at most $t_e-1$ and $\Phi^k(0)=\sum_{j\in\mathbf Q}\lambda_j^{\mathbf Q}(0)k_j^{(e-1)}=k$. Hence $\{k_l^{(e)}=\Phi^k(\alpha_l^{(e)})\}$ are valid shares of the same $k$, and $pk_{\C{}}^{(e)}=g_2^k=pk_{\C{}}$.}

\emph{Audit completeness.} {For an honest response, $\hat e(\bar q_i^{(e)},g_2)=\hat e(bm,g_2^{k_i^{(e)}})=\hat e(bm,vk_i^{(e)})$, so $\Audit$ accepts it.}
\end{IEEEproof}

\subsection{Security of \PPBTS}

\begin{theorem}[Security of $\PPBTS$]
\label{theo:pbts_security}
Assume that the threshold BLS endorsement core is unforgeable in the random-oracle model, $\mathsf{Sig}$ is EUF-CMA secure, and the NIZK is
knowledge-sound and zero-knowledge. Assume further that the canonical encodings are unambiguous, $H_0$ and $H_1$ are collision resistant, and the target-domain governance registry provides non-equivocating
epoch checkpoints. If DKG and resharing are maliciously secure with authenticated private channels, completed refreshes, and timely
erasure of obsolete epoch-local secrets, then $\PPBTS$ satisfies the four security properties defined in Section~\ref{buildingblock}.
\end{theorem}

\begin{IEEEproof}
For predicate unforgeability, knowledge soundness extracts a witness from every accepted request. Any valid endorsement absent from the completed-session log and associated with no witness satisfying the selected predicate constitutes a forgery against the threshold endorsement core.

Request privacy follows from fresh exponent blinding and NIZK zero-knowledge: the committee-side transcript reveals neither the challenged representative nor its private witness before either candidate is linked to a subsequently published object or final endorsement.

For context-bound response non-frameability, an attributable response must contain a valid signature
$\gamma_i^{(e)}$ on $(\mathsf{tag}_{\mathsf{resp}},i,e,\mathsf{rid},
\bar q_i^{(e)})$. The request identifier binds the response to $x$, the predicate proof, the source--target context, and epoch, while the anchored roster binds $avk_i^{(e)}$ to member $i$. Framing an uncorrupted member therefore requires forging $\mathsf{Sig}$, finding a collision in the canonical
request encoding, or equivocating on an anchored epoch checkpoint.

Finally, maliciously secure resharing preserves the global secret. Fresh sharing randomness and timely erasure prevent fewer than $t_e$ corruptions in each epoch from accumulating into a cross-epoch reconstruction.
\end{IEEEproof}

\subsection{Security of \CrossDID}
\label{sec:crossdid_secure}
{The typed-object interface inherits the $\PPBTS$ properties; the system layer binds each endorsement to a typed object and enforces monotone revocation-state acceptance.}

Let $L_{{\theta}}=({\theta},sid,e,\mathsf{ctx},
\mathsf{prd},\mathsf{aux}_{{\theta}})$ denote the type-specific public leakage. The corresponding relation
$\mathcal R_{{\theta}}$ checks the source authorization and finality evidence, object consistency, and the binding between $O_{{\theta}}$ and $L_{{\theta}}$. The public object $O_{{\theta}}$ is visible after publication;
privacy applies to the blinded signing interaction, private witnesses, commitment openings, and undisclosed attributes.

For the system-level authenticity experiment, the adversary wins if the target domain accepts a typed object or credential whose required $\CICS$ relation or verification condition is false, or whose endorsement is absent from the completed-session log. For rollback safety, it wins if, after sequence number $s$ has been accepted for a source context,
the same target domain subsequently accepts a revocation state with sequence number $s'\le s$. The remaining system-level advantages are the direct compositions of the corresponding $\PPBTS$ experiments with the typed-object and presentation interfaces.

 \subsubsection{Supporting Lemmas} 
 \begin{lemma}[Typed-state and Context Binding]
\label{lem:typed_binding}
Assume canonical encodings and collision resistance of $H_0$. A valid endorsement for $({\theta},O_{{\theta}},\xi_{{\theta}})$ cannot be reused for a
distinct tuple $({\theta}',O'_{{\theta}'},\xi'_{{\theta}'})$ except with negligible probability.
\end{lemma}

\begin{IEEEproof}
The point certified by $\PPBTS$ is
\begin{equation}
\mu_{{\theta}}=
H_0\!\left(
\left\langle
\mathsf{tag}_{\mathsf{sig}},
H_0(\langle\mathsf{tag}_{\mathsf{obj}},{\theta},O_{{\theta}}\rangle),
\xi_{{\theta}}
\right\rangle
\right).
\label{eq:typed_signing_point}
\end{equation}
The domain-separation tags and canonical encodings bind the object type, object value, source--target context, epoch, predicate, and public evidence context to the certified point. Two distinct tuples therefore produce distinct points unless either invocation of $H_0$ collides. Without a collision, a valid endorsement for a new tuple absent from the completed-session log violates $\PPBTS$ predicate unforgeability.
\end{IEEEproof}

\begin{lemma}[Audited Response Consistency]
\label{lem:share_consistency}
Let $x=(\xi,bm)$ and $\rho_i^{(e)}
=(i,e,\mathsf{rid},\bar q_i^{(e)},\gamma_i^{(e)})$.
If $\Audit(i,x,\pi_{\mathsf{zk}},\rho_i^{(e)},\tau^{(e)})$ returns $(1,\bot)$, then $\bar q_i^{(e)}=bm^{k_i^{(e)}}$, except with negligible probability. Moreover, evidence against an uncorrupted member cannot be produced for a response that the member did not authenticate for the same
request context and epoch.
\end{lemma}

\begin{IEEEproof}
The auditor authenticates $\tau^{(e)}$ against the anchored checkpoint, resolves $(vk_i^{(e)},avk_i^{(e)})$ from the roster, recomputes $\mathsf{rid}$ from $(x,\pi_{\mathsf{zk}})$, and verifies $\gamma_i^{(e)}$ on the exact response certificate. For an authenticated certificate, it checks
\begin{equation}
\hat e(\bar q_i^{(e)},g_2)
=
\hat e(bm,vk_i^{(e)}).
\label{eq:audited_response}
\end{equation}
Because $vk_i^{(e)}=g_2^{k_i^{(e)}}$ and the pairing is non-degenerate, Equation~\eqref{eq:audited_response} holds exactly for $\bar q_i^{(e)}=bm^{k_i^{(e)}}$. If the authentication check fails, $\Audit$ returns $(0,\bot)$ rather than attributing the response.
Producing $(0,\mathsf{ev})$ against a member for a response it did not authenticate contradicts context-bound response non-frameability.
\end{IEEEproof}

\begin{lemma}[Target-side Rollback Safety]
\label{lem:rollback_safety}
After a target domain accepts sequence number $s$ for a source context, it rejects every subsequently presented revocation object with sequence number $s'\le s$.
\end{lemma}

\begin{IEEEproof}
The target-domain transition first verifies the typed endorsement and then requires the presented sequence number to exceed the latest accepted sequence number for the same source context. Because the stored value is updated atomically and never decreases, every state with $s'\le s$ is rejected. 
\end{IEEEproof}

\subsubsection{System Security Theorem of \CrossDID}
Let $\epsilon_{\mathsf{pred\mbox{-}uf}}$,
$\epsilon_{\mathsf{req\mbox{-}priv}}$,
$\epsilon_{\mathsf{resp\mbox{-}nf}}$, and $\epsilon_{\mathsf{pro}}$ denote the advantages in the four $\PPBTS$ experiments. Let $\epsilon_{\mathsf{src}}$ bound failures of source authorization and finality evidence, $\epsilon_{\mathsf{bind}}$ bound commitment binding failures, $\epsilon_{\mathsf{ads}}$ bound Merkle and
sparse-Merkle proof failures, and $\epsilon_H$ bound a collision in the typed-object encoding. For system-level privacy, let $\epsilon_{\mathsf{hide}}$ and
$\epsilon_{\mathsf{pres\mbox{-}zk}}$ bound commitment hiding and the zero-knowledge error of the presentation proofs.

\begin{theorem}[System Security of $\CrossDID$]
\label{theo:crossdid_security}
For every PPT system adversary, there exist component adversaries such that
\begin{equation}
\begin{aligned}
\mathsf{Adv}^{\mathsf{auth}}_{\CrossDID}
&\le
\epsilon_{\mathsf{pred\mbox{-}uf}}
+\epsilon_{\mathsf{src}}
+\epsilon_{\mathsf{bind}}
+\epsilon_{\mathsf{ads}}
+2\epsilon_H,\\
\mathsf{Adv}^{\mathsf{priv}}_{\CrossDID}
&\le
\epsilon_{\mathsf{req\mbox{-}priv}}
+\epsilon_{\mathsf{hide}}
+\epsilon_{\mathsf{pres\mbox{-}zk}},\\
\mathsf{Adv}^{\mathsf{audit}}_{\CrossDID}
&\le
\epsilon_{\mathsf{resp\mbox{-}nf}},\\
\mathsf{Adv}^{\mathsf{pro}}_{\CrossDID}
&\le
\epsilon_{\mathsf{pro}},\\
\Pr[
\mathsf{Exp}^{\mathsf{roll}}_{\CrossDID,\mathcal A}=1]
&=0.
\end{aligned}
\label{eq:crossdid_security_bounds}
\end{equation}
The rollback bound assumes authentic target-domain state and correct execution of the target-domain transition logic.
\end{theorem}

\begin{IEEEproof}
Consider a typed object or credential accepted by the target domain. By Lemma~\ref{lem:typed_binding}, the accepted endorsement is bound to one object type, value, and context unless a collision occurs in the nested typed-object encoding. If the endorsement is absent from the completed-session log or no witness satisfies its type-specific relation, the adversary violates predicate unforgeability of
$\PPBTS$. The remaining ways to accept an invalid object require forging source authorization or finality evidence, violating commitment binding, or causing an invalid Merkle or sparse-Merkle statement to verify. This proves the authenticity bound. Credential validity follows from the same argument and the issuer, membership, selective-disclosure, and non-revocation checks performed by $\CrossVerify$.

For privacy, consider two executions with identical public leakage $L_{{\theta}}$. The committee-side endorsement transcripts are indistinguishable by request privacy of $\PPBTS$. Commitment hiding and
zero-knowledge of the presentation proofs additionally hide commitment openings and undisclosed attributes. The guarantee does not hide a published $O_{{\theta}}$ from the target verifier or provide unlinkability across repeated presentations.

For accountability, Lemma~\ref{lem:share_consistency} ensures that
every certificate accepted by $\Audit$ is algebraically consistent. A certificate with invalid request, roster, context, proof, or member authentication is rejected as $(0,\bot)$ and creates no blame. Attributing evidence to a response not authenticated by an uncorrupted member violates context-bound response non-frameability.

For committee evolution, Theorem~\ref{theo:ppbts_correctness} preserves $pk_{\C{}}$ across accepted refreshes, while proactive security prevents sub-threshold corruptions from accumulating across epochs under authenticated private resharing and timely erasure.
Finally, Lemma~\ref{lem:rollback_safety} makes rollback after target-domain acceptance impossible under correct transition execution.
\end{IEEEproof}

\section{Experiments and Evaluation} 
\label{sec:evaluation}

\subsection{Experimental Setup} 
\textbf{Experimental settings.} 
We implement $\CrossDID$ across our previous work MaskID\footnote{\url{https://github.com/zhijitech/MaskID}} on FISCO BCOS and a Veramo\footnote{\url{https://github.com/decentralized-identity/veramo}} verifier connected to a private Ethereum network. All components communicate over a LAN. Committee and blockchain services run on a server with two Intel Xeon E5-2680 v3 CPUs at 2.50 GHz, while the client runs on an Intel Core i7-11800H laptop with 16 GB RAM.
The BLS core uses SHA-256 with a deterministic mapping to {$\mathbb G_1$}. The primitive-level {$\PPBTS$} prototype executes its core pairing operations off-chain. {To evaluate on-chain overhead, we separately implement the target-side endorsement and sparse-Merkle verification logic via EVM precompiles over BN254.} The default committee size is $n_e=20$, with $f_e=\lfloor(n_e-1)/3\rfloor=6$ and threshold $t_e=2f_e+1=13$. We vary $n_e$ from 20 to 100 in the scaling experiments. Both the Merkle tree and sparse Merkle tree have depth 32. Each runtime experiment is repeated 10 times, and the mean is reported. Communication and storage costs are measured from serialized
artifacts and persistent records.

\textbf{Baselines.}
We compare $\CrossDID$ with RC-IoT~\cite{xie2023cross},
CrossCert~\cite{tran2024crosscert}, and DAVE-CC~\cite{davecc2025}, three DID-oriented cross-chain schemes supporting identity or credential verification. Because their workflows and functionality differ, we compare runtime, communication cost, and
storage cost only over the common target-domain verification path and discuss unsupported functions separately.
{We implement the baselines according to their published specifications and available public artifacts, and evaluate all schemes on the same hardware.}

\subsection{Performance of \PPBTS}
\begin{table}[!t]
\centering
\caption{Main cryptographic operation counts in $\PPBTS$.}
\label{tab:ppbts_crypto_counts}
\small
\setlength{\tabcolsep}{6pt}
\begin{tabular}{@{}
  >{\centering\arraybackslash}p{0.20\columnwidth}
  >{\centering\arraybackslash}p{0.60\columnwidth}@{}}
\toprule
Algorithm & Cryptographic operations \\
\midrule
$\Setup$
& $\mathsf{NIZK.Setup}+\mathsf{Sig.Setup}$ \\

$\UEval$
& $H_G+E_1+P_{\mathsf{zk}}$ \\

$\CEval$
& $E_1+V_{\mathsf{zk}}+S_{\mathsf{sig}}$ \\

$\Audit$
& $2P_{\mathsf{pair}}+V_{\mathsf{zk}}+V_{\mathsf{sig}}$ \\

$\UAgg$
& $(s+1)E_1+(s-1)M_1$ \\

$\Verify$
& $H_G+2P_{\mathsf{pair}}$ \\
\bottomrule
\end{tabular}
\begin{tablenotes}[flushleft]
\footnotesize
\item \textit{Note.}
$E_1$, $M_1$, $H_G$, and $P_{\mathsf{pair}}$ denote exponentiation
and multiplication in {$\mathbb G_1$}, hashing into {$\mathbb G_1$}, and a pairing term,
respectively. $P_{\mathsf{zk}}$ and $V_{\mathsf{zk}}$ denote NIZK
proving and verification; $S_{\mathsf{sig}}$ and
$V_{\mathsf{sig}}$ denote response signing and verification.
Here, $s=|\mathbf I|${; the $\UAgg$ row excludes the $\Audit$ it invokes on each response}.
\end{tablenotes}
\end{table}

Table~\ref{tab:ppbts_crypto_counts} reports online $\PPBTS$ cryptographic costs per invocation; pairings occur in $\Audit$ and $\Verify$, and $\UAgg$ additionally invokes $\Audit$ on each received response.

\begin{figure}[!t]
\centering
\vspace{-0.2cm}
  \includegraphics[width=0.48\linewidth]
  {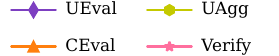}
  \label{fig:ppbts_onlineHalfColumn_runtime}
  \includegraphics[width=0.48\linewidth]
  {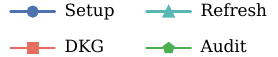}
  \label{fig:ppbts_commiteeHalfColumn_runtime}
\vspace{-0.5cm}

\subfloat[Online runtime]{
  \includegraphics[width=0.48\linewidth]
  {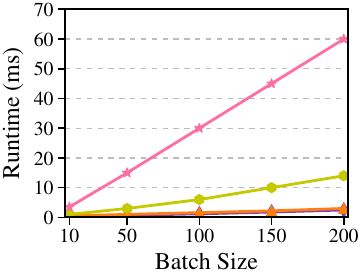}
  \label{fig:ppbts_online_runtime}
}
\subfloat[Committee-side runtime]{
  \includegraphics[width=0.48\linewidth]
  {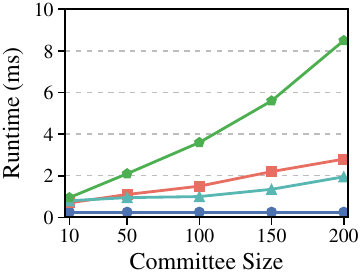}
  \label{fig:ppbts_maintenance_runtime}
}

\par\vspace{-0.12cm}
\subfloat[Online communication]{
  \includegraphics[width=0.48\linewidth]
  {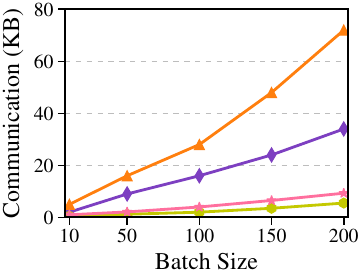}
  \label{fig:ppbts_online_comm}
}
\subfloat[Committee-side communication]{
  \includegraphics[width=0.48\linewidth]
  {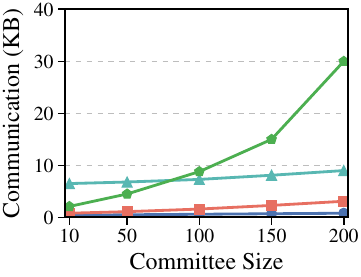}
  \label{fig:ppbts_maintenance_comm}
}

\par\vspace{-0.12cm}
\subfloat[Online storage]{
  \includegraphics[width=0.485\linewidth]
  {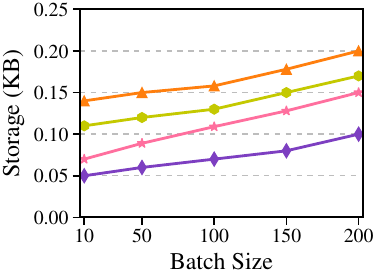}
  \label{fig:ppbts_online_storage}
}
\subfloat[Committee-side storage]{
  \includegraphics[width=0.485\linewidth]
  {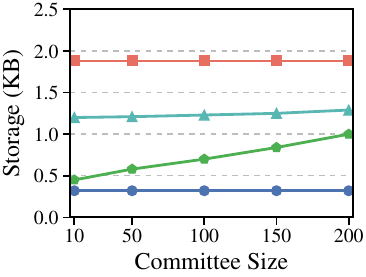}
  \label{fig:ppbts_maintenance_storage}
}
\vspace{-0.1cm}
\caption{Primitive-level performance of $\PPBTS$.}
\label{fig:ppbts_primitive_cost}
\vspace{-0.25cm}
\end{figure}

{Fig.~\ref{fig:ppbts_primitive_cost} reports local costs, excluding network latency, ledger confirmation, failure handling, and the circuit costs in Table~\ref{tab:nizk_cost}.}
Fig.~\ref{fig:ppbts_primitive_cost}(a) illustrates that the online runtime grows approximately linearly with batch size. {$\Verify$ dominates due to pairing checks, whereas $\UEval$, $\CEval$, and $\UAgg$ remain lightweight. In Fig.~\ref{fig:ppbts_primitive_cost}(b), $\Setup$ is nearly constant, $\DKG$ and $\Refresh$ scale with the committee size, and $\Audit$ grows with the number of audited responses. Fig.~\ref{fig:ppbts_primitive_cost}(c) shows that online bandwidth increases with workload, while aggregation keeps the verifier-facing endorsement compact. Fig.~\ref{fig:ppbts_primitive_cost}(d) attributes most intra-committee traffic to share exchange, refresh, and audit messages. Fig.~\ref{fig:ppbts_primitive_cost}(e) and (f) report sub-kilobyte online artifacts and a committee state of a few kilobytes.}

\begin{figure*}[!t]
\centering
\includegraphics[width=0.85\linewidth]{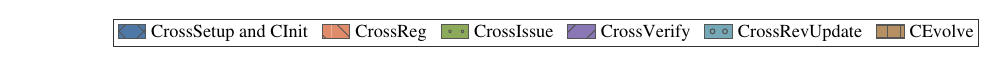}
\vspace{-0.3cm}

\subfloat[Time]{
\includegraphics[width=0.32\linewidth]{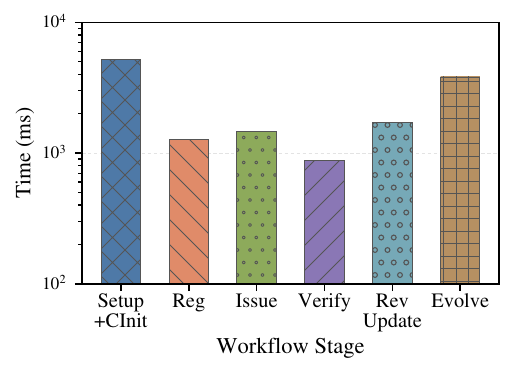} 
\label{fig:cross_performance_time}
}
\subfloat[Communication]{
\includegraphics[width=0.32\linewidth]{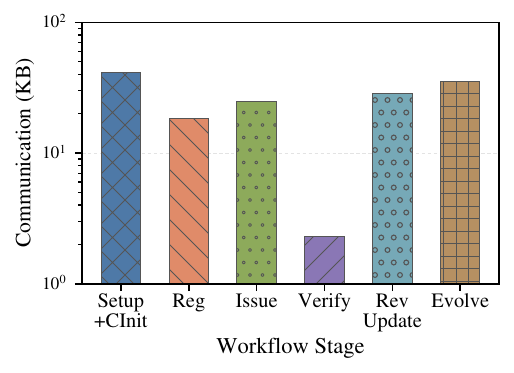} 
\label{fig:cross_performance_comm}
}
\subfloat[Storage]{
\includegraphics[width=0.32\linewidth]{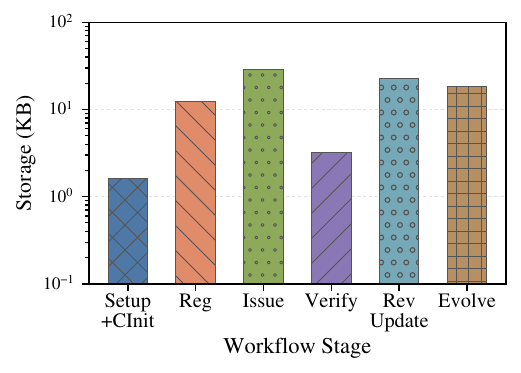}
\label{fig:cross_performance_storage}
}
\caption{End-to-end performance of the $\CrossDID$ workflow.}
\label{fig:cross_did}
\end{figure*}

\begin{figure*}[!t]
\centering
\vspace{-0.3cm}
\includegraphics[width=0.85\linewidth]{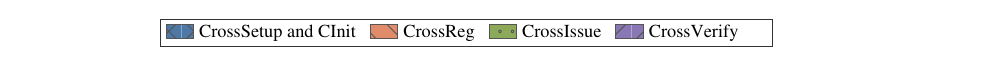}

\subfloat[Procedure latency]{
\includegraphics[width=0.33\linewidth]{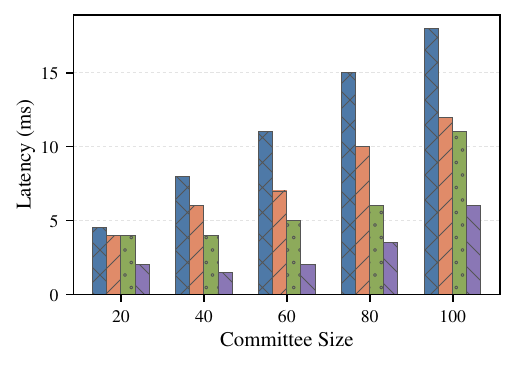}
\label{fig:cross_commitee_time}
}
\subfloat[Procedure communication]{
\includegraphics[width=0.33\linewidth]{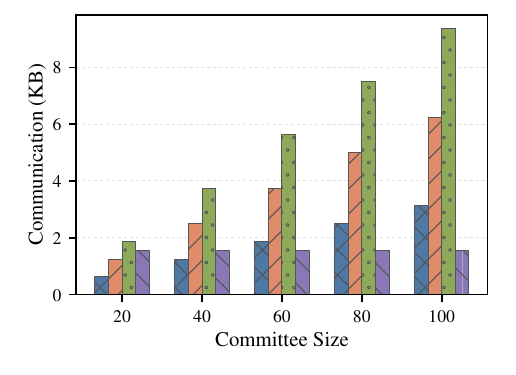}
\label{fig:cross_commitee_communication}
}
\subfloat[Verifier-side latency ]{
\includegraphics[width=0.33\linewidth]{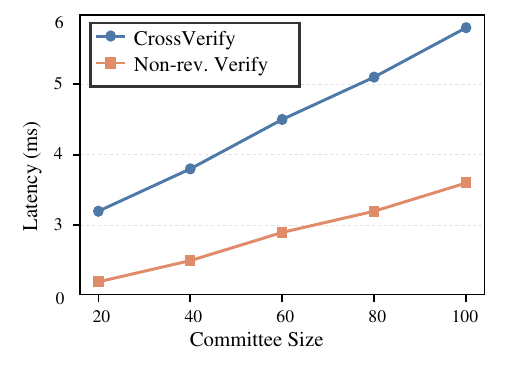}
\label{fig:cross_commitee_vl}
}
\caption{Performance of cross-chain identity management operations in $\CrossDID$ across varying committee sizes (excluding client NIZK and ledger costs to isolate committee-side performance).}
\label{fig:cross_performance}
\end{figure*}

 \subsection{Performance of \CrossDID} 

\subsubsection{\CICS\  Service Performance}
\textbf{Workflow performance.}
Fig.~\ref{fig:cross_did} evaluates the main workflow, including client-side predicate-proof generation, while $\CrossAudit$ is evaluated separately in Fig.~\ref{fig00231}.

{Fig.~\ref{fig:cross_did}(a) shows that initialization ($\CrossSetup$ and $\CInit$) is the main one-time overhead, while $\CrossReg$, $\CrossIssue$, $\CrossVerify$, $\CrossRevUpdate$, and $\CEvolve$ incur lower latency.}
Fig.~\ref{fig:cross_did}(b) shows that operations involving committee coordination or state updates generate more traffic, whereas aggregation keeps the evidence delivered to verifiers compact. Fig.~\ref{fig:cross_did}(c) shows that persistent storage remains within tens of kilobytes across all stages, mainly comprising certified roots, revocation records, and epoch metadata. 

\textbf{Cross-chain operation performance with varying committee sizes.}
Fig.~\ref{fig:cross_performance} evaluates the latency, communication, and verifier costs of core $\CrossDID$ operations as the committee size scales. {Client-side NIZK proving and ledger confirmation are excluded because they are independent of committee size.}
Fig.~\ref{fig:cross_performance}(a) shows that initialization, registration, and issuance grow approximately linearly, since larger committees generate and aggregate more partial responses.
Fig.~\ref{fig:cross_performance}(b) exhibits a similar trend for communication, whereas the volume of $\CrossVerify$ remains nearly constant because threshold aggregation exposes only a compact endorsement to the verifier. As shown in Fig.~\ref{fig:cross_performance}(c), target-domain and non-revocation verification increase only mildly and remain lightweight. 

\begin{figure}[!t]
\centering
\subfloat[Verification throughput]{
\includegraphics[width=0.48\linewidth]{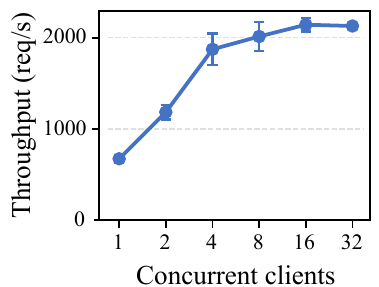}
\label{fig:crossverify_throughput}
}
\subfloat[Verification latency]{
\includegraphics[width=0.48\linewidth]{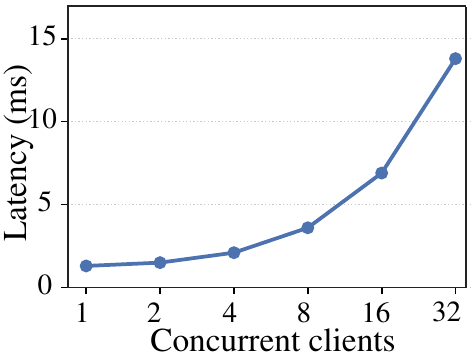}
\label{fig:crossverify_latency}
}
\caption{Concurrent performance of the compact
target-domain verification core.}
\label{fig:crossverify_concurrency}
\end{figure}

\textbf{Concurrent verification.}
 {Fig.~\ref{fig:crossverify_concurrency} assesses verifier concurrency using pre-constructed endorsements and state proofs, excluding credential generation and ledger, network, and committee delays. Throughput increases by more than threefold and stabilizes near its maximum, while latency increases approximately linearly with the number of concurrent clients, reaching 13.8~ms at 32 clients.}

\begin{figure}[!t]
\centering
\subfloat[Revocation update and verification latency ]{
\includegraphics[width=0.485\linewidth]{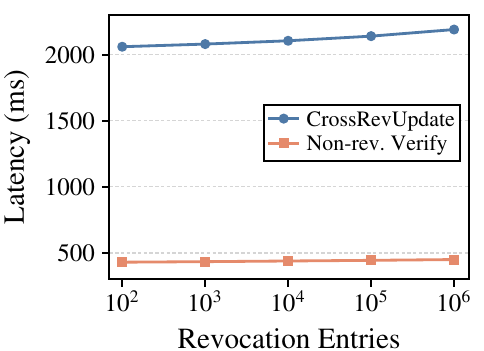}
\label{fig:cross_rev_latency}
}
\subfloat[Per-request revocation evidence size]{
\includegraphics[width=0.485\linewidth]{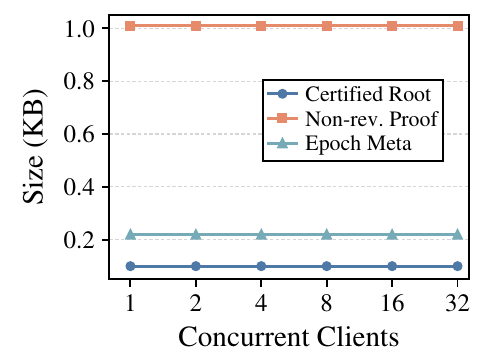}
\label{fig:cross_rev_comm}
}
\caption{Revocation performance of $\CrossDID$.}
\label{fig:cross_did_rev}
\end{figure}

\textbf{Revocation performance.} 
Fig.~\ref{fig:cross_did_rev} evaluates the scalability of revocation
processing and its verifier-facing evidence. As shown in
Fig.~\ref{fig:cross_did_rev}(a), $\CrossRevUpdate$ grows only modestly
across four orders of magnitude in revocation entries, while
$\CrossVerNonRev$ remains nearly constant. This is because the
fixed-depth sparse Merkle tree allows verification against a certified
root without scanning the revocation set.
Fig.~\ref{fig:cross_did_rev}(b) further shows that the certified root,
non-revocation proof, and epoch metadata retain constant per-request
sizes as concurrency increases. 

\begin{table}[!t]
\centering
\caption{Costs of the Groth16~\cite{groth2016size} predicate proofs.}
\label{tab:nizk_cost}
\small
\setlength{\tabcolsep}{5pt}
\begin{tabular}{@{}l r r r r@{}}
\toprule
Relation  & Constraints
& Prove (ms) & Verify (ms) & Proof (bytes) \\
\midrule
$\mathcal R_{\mathsf{reg}}$
& 35,712 & 1,573.16 & 19.99 & 256 \\

$\mathcal R_{\mathsf{iss}}$
& 59,450 & 1,615.99 & 16.08 & 256 \\

$\mathcal R_{\mathsf{rev}}$
& 63,782 & 1,721.04 & 13.83 & 256 \\
\bottomrule
\end{tabular}
\end{table}

\textbf{NIZK predicate costs.} We instantiate the NIZK predicate proofs using the Groth16 zk-SNARK~\cite{groth2016size} over BN254.
Table~\ref{tab:nizk_cost} separately reports the client-side Groth16 proving cost and committee-side proof-verification cost. {Issuance and revocation produce larger circuits because of their membership and state-transition checks, yet proving remains within 1.57--1.72\,s, verification stays below 20\,ms, and each proof occupies 256 bytes. For $\mathcal R_{\mathsf{reg}}$, the circuit binds a checkpoint with externally verified consensus finality.}

\textbf{Target-chain gas cost.}
Table~\ref{tab:evm_gas} reports the gas costs of the target-chain operations in $\CrossDID$. $\CrossReg$ and $\CrossIssue$ incur no separate target-chain transactions, as their certified outputs are processed by $\CrossVerify$. The combined $\CrossVerify$ path costs 167,375 gas, mainly due to pairing verification, while state anchoring is cheaper.

\begin{table}[!t]
\centering
\caption{Gas costs of \CrossDID\ target-chain operations.}
\label{tab:evm_gas}
\small
\setlength{\tabcolsep}{6pt}
\begin{tabular}{@{}
  >{\raggedright\arraybackslash}p{0.72\columnwidth}
  >{\centering\arraybackslash}p{0.20\columnwidth}@{}}
\toprule
Protocol operation & Gas \\
\midrule
$\CrossSetup/\CInit$: initial state anchoring
    & 89,079 \\
$\CrossVerify$: endorsement check
    & 140,273 \\
$\CrossVerify$: non-revocation check
    & 48,350 \\
$\CrossVerify$: combined on-chain path
    & 167,375 \\
State anchoring after $\CrossRevUpdate/\CEvolve$
    & 37,779 \\
\bottomrule
\end{tabular}
\begin{tablenotes}[flushleft]
\footnotesize
\item \textit{Note.}
Gas is measured from transaction receipts.
$\CrossReg$ and $\CrossIssue$ cause no separate target-chain transactions; their certified outputs are processed by $\CrossVerify$. The last row updates an already initialized epoch checkpoint and revocation root.
\end{tablenotes}
\end{table}

\subsubsection{\CGE\ Maintenance Performance}
Fig.~\ref{fig00231}(a) shows that $\CInit$ remains stable as the
committee grows, whereas $\CEvolve$ increases moderately because more
shares must be refreshed and redistributed. 

 \subsubsection{\CAM\ Audit Performance} 
\begin{figure}[!t]
\centering
\subfloat[Committee initialization and evolution latency]{
  \includegraphics[width=0.485\linewidth]{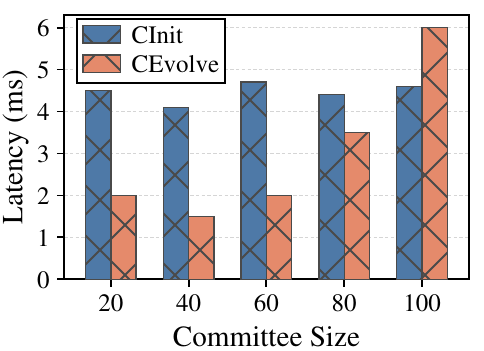}
  \label{fig:update_time}
}
\subfloat[Accountability audit latency]{
  \includegraphics[width=0.485\linewidth]{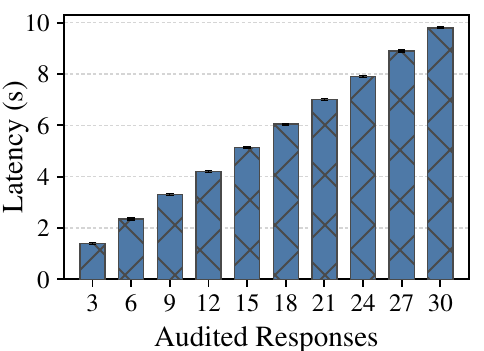}
  \label{fig:tracing_time}
}
\centering
\caption{Performance of accountability auditing and committee evolution
in $\CrossDID$. }\label{fig00231}
\end{figure}

 Fig.~\ref{fig00231}(b) shows that audit latency grows linearly with the number of disputed responses. The request context and NIZK proof are verified once per disputed batch, while each response undergoes independent authentication and pairing checks. 

\begin{figure*}[!t]
\centering
\subfloat[Time]{
\includegraphics[width=0.32\linewidth]{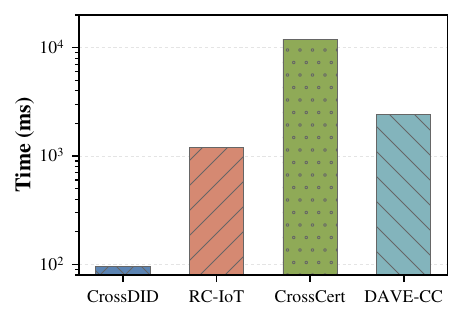}
\label{fig:baseline_time}
}
\subfloat[Communication]{
\includegraphics[width=0.32\linewidth]{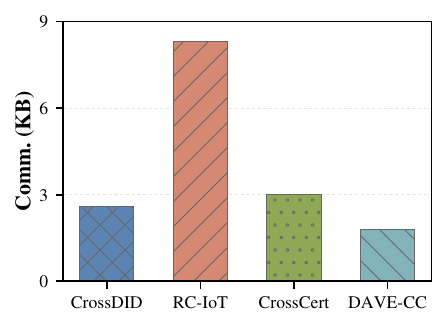}
\label{fig:baseline_comm}
}
\subfloat[Storage]{
\includegraphics[width=0.32\linewidth]{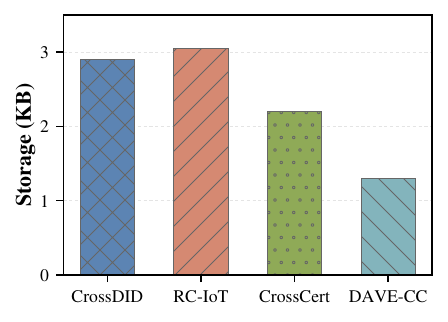}
\label{fig:baseline_storage}
}
\caption{Target-domain verification cost comparison with DID-oriented cross-chain schemes.}
\label{fig:cross_did_vs_identity}
\setlength{\abovecaptionskip}{-0.2cm}
\setlength{\belowcaptionskip}{-0.2cm}
\end{figure*}

\subsection{Comparison with DID-oriented Baselines}
{Unlike the verifier-core microbenchmark in Fig.~\ref{fig:crossverify_concurrency}, this experiment evaluates the  target-side verification overhead of each scheme, including native presentation checks, cross-chain state evidence, and revocation proofs, but not initialization, committee operations, or network and ledger delays.} 

Under the common comparison boundary, Fig.~\ref{fig:cross_did_vs_identity}(a) shows that $\CrossDID$ completes target-domain verification in 95~ms, achieving {at least} a 12.6$\times$ speedup over the evaluated baselines. 
Fig.~\ref{fig:cross_did_vs_identity}(b) and Fig.~\ref{fig:cross_did_vs_identity}(c) show that its
communication and storage costs remain at the KB scale. Although not
uniformly the smallest, these costs already account for the certified
state, revocation metadata, and committee verification material required
by $\CrossDID$.  

\section{Conclusion} \label{sec:conclusions}
{We proposed $\CrossDID$, a privacy-preserving and accountable framework that certifies source-chain registration, issuance, and revocation states for target-chain acceptance. We designed $\PPBTS$ to provide predicate-constrained blind endorsement, attributable malformed responses, and proactive share refresh under a stable verification key. Our analysis establishes state authenticity, selective request privacy, response non-frameability, rollback resistance, and proactive committee security under the stated assumptions, and experiments demonstrate the practicality of $\CrossDID$.}

\bibliographystyle{IEEEtran}
\bibliography{ref}

\end{document}